\documentclass[11pt]{amsart}

\usepackage{fullpage}
\usepackage[utf8]{inputenc}
\usepackage[T1]{fontenc}
\usepackage{amsmath,amssymb,amsthm,mathtools}
\usepackage{enumitem}
\usepackage{graphicx}
\usepackage{xcolor}
\usepackage{float}
\usepackage[normalem]{ulem}

\usepackage{tikz}
\definecolor{oblue}{rgb}{0.0, 0.37, 0.75}
\definecolor{olivedrab}{rgb}{0.42, 0.56, 0.14}
\usetikzlibrary{matrix, positioning, calc, backgrounds}

\usepackage[colorlinks=true,linkcolor=oblue,citecolor=blue,urlcolor=blue]{hyperref}

\newif\ifcomments
\commentstrue
\ifcomments
  \newcommand{\nihan}[1]{{\color{magenta}[\,\textbf{Nihan:} #1\,]}}
  \newcommand{\alain}[1]{{\color{orange}[\,\textbf{Alain:} #1\,]}}
  
  \newcommand{\delete}[1]{\textcolor{red}{\sout{#1}}}
\else
  \newcommand{\nihan}[1]{}
  \newcommand{\alain}[1]{}
  
  \newcommand{\delete}[1]{}
\fi

\theoremstyle{plain}
\newtheorem{theorem}{Theorem}[section]
\newtheorem{proposition}[theorem]{Proposition}
\newtheorem{lemma}[theorem]{Lemma}
\newtheorem{corollary}[theorem]{Corollary}
\newtheorem*{theoremA}{Theorem A}
\newtheorem*{theoremB}{Theorem B}
\theoremstyle{definition}
\newtheorem{definition}[theorem]{Definition}
\newtheorem{notation}[theorem]{Notation}

\theoremstyle{remark}
\newtheorem{remark}[theorem]{Remark}

\newcommand{\F}{\mathbb{F}}
\newcommand{\Z}{\mathbb{Z}}
\newcommand{\Fqbar}{\overline{\F}_q}
\newcommand{\Fbar}{\overline{\F}}
\newcommand{\Gal}{\text{Gal}}
\newcommand{\AC}{\mathcal{A}}
\newcommand{\BC}{\mathcal{B}}
\newcommand{\CC}{\mathcal{C}}
\newcommand{\DC}{\mathcal{D}}
\newcommand{\UC}{\mathcal{U}}
\newcommand{\VC}{\mathcal{V}}
\DeclareMathOperator{\RS}{RS}
\DeclareMathOperator{\GRS}{GRS}
\DeclareMathOperator{\punc}{punc}
\DeclareMathOperator{\shrt}{short}
\DeclareMathOperator{\Supp}{Supp}
\DeclareMathOperator{\supp}{supp}
\DeclareMathOperator{\Cond}{Cond}
\DeclareMathOperator{\ev}{ev}
\DeclareMathOperator{\wt}{wt}
\DeclareMathOperator{\Div}{Div}
\newcommand{\dmin}{d_{\min}}
\newcommand{\Ct}{\widetilde{\CC}}

\newcommand{\at}{{\vec\alpha}_{\text{unp}} }
\newcommand{\map}[4]{
\left\{
\begin{array}{ccc}
#1 & \longrightarrow & #2 \\ #3 & \longmapsto & #4
\end{array}
\right.
}
\newcommand{\coloneqq}{\stackrel{\text{def}}{=}}
\renewcommand{\leq}{\leqslant}
\renewcommand{\le}{\leqslant}
\renewcommand{\geq}{\geqslant}
\renewcommand{\ge}{\geqslant}

\begin{document}

\title{Inverse theorems for MDS codes with small Schur squares}

\author{Alain Couvreur}
\author{Nihan Tan{\i}sal{\i}}
\address{Inria \textbullet{} Laboratoire LIX, École polytechnique, Institut Polytechnique de Paris, 1 rue Honoré d'Estienne d'Orves, 91120 Palaiseau, France}
\email{\{alain.couvreur,nihan.tanisali\}@inria.fr}

\author{Gilles Zémor}
\address{Institut de Mathématiques de Bordeaux, UMR 5251 and Institut Universitaire de France, Université de Bordeaux, 351 cours de la libération, 33405 Talence, France}
\email{zemor@math.u-bordeaux.fr}

\begin{abstract}
In this article, inspired by inverse theorems in additive combinatorics, we give a structural result on codes $\CC$ whose Schur square satisfy $\dim \CC^2 = 2 \dim \CC$. 
We distinguish two regimes. On one hand, If $\CC^2$ is not MDS and
\[
\dmin(\CC^2) \leq n - 2k - 1,
\]
then there exists a set of coordinates $I$ such that the punctured code $\punc(\CC, I)$ is a Reed--Solomon code. On the other hand, if $\CC^2$ is also MDS, we prove that $\CC$ is either an algebraic geometry code from an elliptic curve or a codimension~$1$ subcode of a Reed--Solomon code.
\end{abstract}

\maketitle
\setcounter{tocdepth}{1}
\tableofcontents

\section{Introduction}
In the recent years there has been a growing interest for the study of products of finite dimensional linear subspaces of algebras. The questions arose independently from various research areas. In coding theory, several issues including algebraic decoding relate to the structural properties of codes with respect to the Schur product (\emph{i.e.} the natural product in $\F_q^n$ regarded as a product of rings). In cryptography, products of spaces occur in different branches for independent reasons: it can be used as a formidable tool for cryptanalysis in code-based cryptography and is also useful to identify valuable properties for secret sharing and multi party computation schemes.
We refer the reader to \cite[Section~5]{Ran15} for further details on these applications.
One central observation when studying such products of spaces is the striking analogy with additive combinatorics. Even if there is no straightforward adaptation of additive combinatorics to the theory of products of linear spaces in algebras, many celebrated statements of the former turn out to have their counterparts in the latter. We first summarize additive results that motivate our work.

\subsection{Inverse theorems in additive combinatorics.}
Let $p$ be a prime number and $G = \Z/p\Z$. We are interested in the subsets of $G$. A set $A \subset G$ is called an \emph{arithmetic progression} with difference $d \in G$ if there exist an element $a \in A$ such that
\[
A = \{a + id \mid 0 \leqslant i \leqslant |A| - 1\}.
\]
Given two subsets $S, T \subset G$, the \emph{sumset} $S + T$ is the set of all sums $s + t$ where $s \in S$ and $t \in T$. That is to say
\[
S + T \coloneqq \{s + t \mid s \in S,\ t \in T\}.
\]
The Cauchy--Davenport inequality provides the following lower bound on the sumset
\[
|S + T| \geqslant \min\{|S| + |T| - 1,\ p\}.
\]
The ``inverse problem'' of this equality concerns the classification of pairs of subsets $S, T$ that attain the lower bound. Vosper \cite{Vos56} proved that given $S, T \subset G$ with $|S|, |T| \geqslant 2$, if
\[
|S + T| = |S| + |T| - 1 \leqslant p - 2,
\]
then $S$ and $T$ are arithmetic progressions with the same difference. The second regime is investigated by Hamidoune and Rodseth \cite{HR00}. They proved that if $S, T \subset G$ with $|S|, |T| \geqslant 3$, and
\begin{equation}\label{eq:HR}
7 \leqslant |S + T| = |S| + |T| \leqslant p - 4,
\end{equation}
then $S$ and $T$ are included in arithmetic progressions with the same difference and of respective lengths $|S| + 1$ and $|T| + 1$. Later Hamidoune, Serra, and Zémor generalised this result to arbitrary finite abelian groups \cite{HSZ08}.

\subsection{The linear analogue~: products of finite dimensional subspaces in an algebra}
To our knowledge the first contributions establishing connections between additive combinatorics and products of linear spaces dates back to 2002 with the work of Hou, Leung and Xiang \cite{hlx02} who established an analogue of Kneser theorem for separable field
extensions. Their result was revisited and generalised by Bachoc, Serra and Zémor in \cite{bsz18}. Regarding  \emph{inverse theorems} in particular a characterisation of pairs $(S,T)$ achieving
Cauchy-Davenport bound $\dim ST = \dim S + \dim T -1$, a Vosper
Theorem for finite extensions is given in \cite{bsz17}. For the next critical case and towards an analogue of Freiman Theorem, a characterisation of subspaces of function fields achieving $\dim S^2 = 2 \dim S$ is given in \cite{BCZ18} and an analogue of Freiman's $3k-4$ Theorem is proven in \cite{CZ24} for subspaces of a function field. Other generalisations of Kneser in various algebras are given in \cite{bl15}.

\subsection{The coding theoretic setting}\label{subsec:intro_code}
In this article, our focus is that of error correcting codes, \emph{i.e.} subspaces of the product algebra $\F^n$ where $\F$
denotes a field (usually a finite one). 
The \emph{Schur product} is hence defined as
\[
\forall \vec\alpha, \vec\beta \in \F^n,\quad
\vec\alpha * \vec\beta \coloneqq (\alpha_1 \beta_1, \dots, \alpha_n \beta_n).
\]
The Schur product
of two linear codes $\CC, \DC \subseteq \F^n$ is usually denoted by $\CC * \DC$ and defined as the linear span of all the Schur products of an element of $\CC$ by an element of $\DC$:
\[
\CC * \DC \coloneqq \langle \vec\alpha * \vec\beta \mid \vec\alpha \in \CC,\ \vec\beta \in \DC \rangle.
\]
To ease notation, we omit the `$*$' and will write $\vec\alpha\vec\beta$ and $\CC\DC$ for short.
The coding theoretic analogue of an arithmetic progression is a code that admits a basis in a geometric progression. That is for some $\vec\alpha \in \F^n$ with distinct entries, the code admits a basis of the form
\[
\langle \vec\alpha^A \rangle \coloneqq \langle \vec\alpha^a, \dots, \vec\alpha^{a + (k-1)d} \rangle.
\]
This notion is central in coding theory. Let $\vec{\alpha} \in \F^n$ a vector with distinct entries,
the \emph{Reed--Solomon code} of dimension $k$ associated to the \emph{evaluation sequence} $\vec\alpha$ is defined as
\[
\RS_k(\vec\alpha) \coloneqq \{(f(\alpha_1), \dots, f(\alpha_n)) \mid \deg f < k\} = \langle \mathbf{1}, \vec\alpha, \dots, \vec\alpha^{k-1} \rangle,
\]
where $\mathbf{1}$ denotes the all-one vector $(1, \dots, 1)$.
We add the convention that one of the entries of alpha could be $\infty$ where for $\RS_k(\vec{\alpha})$ we define $f(\infty)$ as the degree $k-1$ coefficient of $f$.
The \emph{generalised Reed--Solomon code} of dimension $k$ associated to $\vec\alpha, \vec{v}$ is the \emph{translation} of $\RS_k(\vec\alpha)$ by a Schur-invertible vector $\vec{v}$. Namely, $\GRS_k(\vec\alpha, \vec{v}) \coloneqq \vec{v} \RS_k(\vec\alpha)$. 
Compared to the aforementioned results where the ambient algebra
was a field, the code setting turns out to be much harder due
to the structure of the ambient algebra which in particular contains zero divisors. To circumvent this difficulty, some coding-theoretic analogues of additive theorems assume the codes are maximum distance separable (MDS) \emph{i.e.} to have a minimum distance $d$ achieving the Singleton bound: $d=n-k+1$. The first result we mention is the coding theoretic analogue of the Cauchy--Davenport inequality. 
\begin{proposition}\label{prop:Randriam_CD}
Let $\CC, \DC \subset \F^n$ be two full support codes. If at least
one of them is MDS, then
\begin{equation}\label{eq:CD}
\dim \CC\DC \geqslant \min\{n,\ \dim \CC + \dim \DC - 1\}.
\end{equation}
\end{proposition}
\begin{proof}
See \cite[Proposition~3.5]{Ran15} or \cite[Theorem~7]{MZ15}.
\end{proof}

The classification of codes attaining the bound in Equation~\eqref{eq:CD} is done by Mirandola and Zémor \cite{MZ15}. They proved for two MDS codes $\CC, \DC$ with $\dim \CC, \dim \DC \geqslant 2$ and $\dim \CC\DC \leqslant n - 2$. If
\[
\dim \CC\DC = \dim \CC + \dim \DC - 1,
\]
then $\CC$ and $\DC$ are generalised Reed--Solomon codes with the same evaluation vector.

\subsection{Our contribution} In this article, we consider the next regime: that of $k$ dimensional MDS codes $\CC \subseteq \F^n$ such that
\[
\dim(\CC^2) = 2k.
\]
In other words, the Schur square has almost minimal dimension. In this setting, the Singleton bound gives $d(\CC^2) \leq n - 2k + 1$, and we distinguish three situations. If
\[
\dmin(\CC^2) = n - 2k + 1,
\]
then $\CC^2$ is MDS and we obtain a structural description of $\CC$ (in particular, $\CC$ is forced into a very restricted family). If
\[
\dmin(\CC^2) \leq n - 2k - 1,
\]
then we prove that $\CC$ has a puncturing which is a Reed--Solomon code. The intermediate case $\dmin(\CC^2) = n - 2k$ is not covered by the previous arguments and is therefore discussed separately. We state our main results in Theorem~A and Theorem~B.

\begin{theoremA}
  Let $\CC \subseteq \F^n$ be an MDS code of dimension $k \geq 6$ with
  $n \geq 2k+3$. Suppose that $\CC^2$ is MDS and
\[
\dim \CC^2 = 2k.
\]
Then, one of the following holds:
\begin{itemize}
    \item (Genus 0) There exist $\vec{v}, \vec{\alpha} \subset \F^n$ where $\vec{\alpha}$ has distinct entries, the Hamming weight of $\vec v$ is $w(\vec v)\geq n-1$
       and such that up to Schur equivalence,
      \[
        \vec{v} \RS_{k-1}(\vec{\alpha}) \subset \CC \subset \RS_{k+1}(\vec{\alpha}).
      \]
    \item (Genus 1) $\CC$ is an elliptic evaluation code in the sense of Definition~\ref{def:gen-elliptic}.
\end{itemize}
\end{theoremA}

\begin{theoremB}
Let $\CC \subseteq \F^n$ be an MDS code with $\dim \CC = k \geqslant 2$. Assume that
\[
\dim \CC^2 = 2 \dim \CC = 2k,
\]
and
\begin{equation}\label{eq:dminB}
d = \dmin(\CC^2) \leqslant n - 2k - 1.
\end{equation}
Then there is a set $I$ with $|I| = n - d$ such that $\punc(\CC, I)$ is a Reed--Solomon code.
\end{theoremB}

\section{Notation, terminology and preliminaries}

Throughout the paper $\F$ will denote a perfect field of characteristic not equal to $2$. In the whole core of the paper, for technical reasons, we first prove the main statements under the assumption that the ground field is algebraically closed. Section~\ref{sec:arithmetic} explains how to ``descend'' to perfect non algebraically closed fields. We shall need to deal with algebraically closed fields in which case we will use the notation $\F$.

\subsection{Codes}
A \emph{code} $\CC$ of length $n$ and dimension $k$ is a $k$-dimensional subspace of $\F^n$ endowed with a metric. Its elements are referred to as \emph{codewords}. We say that $\CC$ is \emph{generated by the matrix} $M \in \F^{k \times n}$, if the rows of $M$ generate $\CC$ as a vector space.
In the sequel, codes are denoted with calligraphic letters such as $\AC,\BC$ or $\CC$. Vectors of $\F^n$ will be denoted by lower case letters with an arrow on the top such as $\vec{x}$ or $\vec{\alpha}$ and matrices are represented with upper case letters.
Also, given a scalar $\lambda \in \F$, we frequently need to consider the constant vector $(\lambda, \dots, \lambda)$. To keep notation simple, such a constant vector will be usually denoted as $\lambda$ too and it will be clear from the context that $\vec{\alpha} + \lambda$ denotes the vector $(\alpha_1 + \lambda, \dots, \alpha_n + \lambda)$. In particular, $\vec{\alpha}+1$ denotes the vector $(\alpha_1+1, \dots, \alpha_n+1)$.
As already mentioned in the introduction, the Schur product, \emph{i.e.} the component-wise product of two vectors is denoted as $\vec{\alpha}\vec{\beta}$ and denotes the vector $ (\alpha_1 \beta_1, \dots, \alpha_n \beta_n)$. Take note that this convention is consistent with the notation $\lambda \vec{x}$ which is the usual notation of scalar multiplication of a vector but can be interpreted as the Schur product of the vectors $(\lambda, \dots, \lambda)$ and $\vec{x}$, leading to the very same result.

The Schur product should not be confused with
 the canonical inner product, which is denoted 
\[(\vec{a} ~|~ \vec{b}) \coloneqq \sum_{i=1}^n a_i b_i\]
and the  \emph{dual code} $\CC^\perp$ is the orthogonal of $\CC$ w.r.t. this bilinear form. 
In this paper, we consider the Hamming weight on the codewords, that is the number of its nonzero coordinates. We denote by $[1,n]$ the set $\{1, \dots, n\}$. The \emph{support} of a word $\vec{c} \in \F^n$ is defined as
\[
\Supp(\vec{c}) \coloneqq \{i \in [1,n] \mid c_i \neq 0\}.
\]
The support $\Supp(\CC)$ of a code $\CC$ is the union of the supports of its elements and a code is said to have \emph{full support} if $\Supp(\CC) = [1,n]$. The \emph{Hamming weight} of a vector $\vec{c}\in \F^n$ is denoted by $w(\vec{c})$. This endows $\F^n$ with the \emph{Hamming distance}, which is defined as the weight of the difference of two vectors. The minimum  {distance} of a code $\CC$, denoted by $\dmin(\CC)$, is the shortest Hamming  distance between two different codewords. Equivalently, because of linearity, this is the least Hamming weight of a nonzero codeword. The Singleton bound states that for any code $\CC$,
\begin{equation}\label{eq:Singleton}
\dmin(\CC) \leqslant n - k + 1.
\end{equation}

\begin{definition}[MDS Codes]
A code $\CC \subseteq \F^n$ of dimension $k$ and generator matrix $M$ is called \emph{maximum distance separable} (MDS) if $\dmin(\CC) = n - k + 1$.
\end{definition}

Recall that the MDS property is stable by duality: for any MDS code $\mathcal{C}$ the code
$\mathcal{C}^\perp$ is MDS too.

\begin{definition}
Let $\CC \subseteq \F^n$ be a code and $I \subseteq [1,n]$ where $[1,n]$ denotes $\{1, \dots, n\}$. The \emph{puncturing} of $\CC$ on $I$ is defined as
\[
\punc(\CC, I) \coloneqq \{(c_j)_{j \in I} : (c_1, \dots, c_n) \in \CC\}.
\]
The \emph{shortening} of $\CC$ on $I$ is defined as
\[
\shrt(\CC, I) \coloneqq \{(c_j)_{j \in I} : (c_1, \dots, c_n) \in \CC \text{ and } c_i = 0 \text{ for all } i \notin I\}.
\]
\end{definition}

\begin{proposition}[{\cite[Theorem 1.5.1]{HP03}}]\label{prop:punct_MDS}
If $\CC$ is MDS, then any puncturing or shortening of $\CC$ is again MDS.
\end{proposition}

\begin{lemma}
Let $\DC_1, \DC_2 \subseteq \F^n$ be linear codes and $I \subset [1,n]$. Set $\CC = \DC_1 + \DC_2$. Then
\[
\punc_I(\CC) = \punc_I(\DC_1) + \punc_I(\DC_2).
\]
Moreover, if $\DC_1 \cap \DC_2 = \{0\}$ and $\punc_I$ is injective on $\CC$, then
\[
\punc_I(\CC) = \punc_I(\DC_1) \oplus \punc_I(\DC_2).
\]
\end{lemma}
\begin{remark}[{\cite[Theorem 1.5.7]{HP03}}]\label{rem:duality}
For any linear code $\CC \subseteq \F_q^n$ and any subset of coordinates $I \subseteq [1,n]$, puncturing and shortening are dual operations:
\[
\shrt(\CC, I)^\perp = \punc(\CC^\perp, I) \quad\text{and}\quad \punc(\CC, I)^\perp = \shrt(\CC^\perp, I).
\]
\end{remark}

\subsection{Further properties of Schur product}
In this subsection, we give some properties of Schur product which was defined in Section~\ref{subsec:intro_code} and how it interacts with other notions.

Puncturing is distributive over the Schur product operation as for any $c, d \in \F$ and any $I \subseteq [1,n]$ we have
\begin{equation}\label{eq:punc-distrib}
\punc(\CC, I)\punc(\DC, I) = \punc(\CC\DC, I).
\end{equation}
In addition, we recall the following classical statement. 

\begin{lemma}\label{lem:schur_and_duals}
The Schur product satisfies a natural adjunction property
w.r.t the canonical inner product, namely,
\[\forall \vec{a},\vec{b},\vec{c} \in \F^n,\quad (\vec{a} ~|~ \vec{b}\vec{c}) = \sum_{i=1}^n a_ib_ic_i = (\vec{a}\vec{b} ~|~ \vec{c}).\]
Therefore, 
$\BC = {(\CC\DC )}^\perp$ implies that $(\BC\CC)^\perp \supseteq \DC$. 
\end{lemma}

\begin{definition}[Conductor]
Let $\CC \subseteq \F^n$ and $\DC \subseteq \F^n$ be two codes. The \emph{conductor} of $\UC$ in $\VC$ is
\[
\Cond(\CC, \DC) \coloneqq \{\vec{x} \in \F^n \mid \vec{x}\CC \subseteq \DC\}.
\]
\end{definition}

\begin{proposition}[{\cite[Lemma~7]{CMP17}}]\label{prop:cond}
Let $\CC \subseteq \F^n$ and $\DC \subseteq \F^n$ be two codes. Then, we have
\[
\Cond(\CC, \DC) = {\bigl(\CC\DC^\perp\bigr)}^\perp.
\]
\end{proposition}

\subsection{Further notation and conventions}
We say that a vector $\vec{f}\in \F^n$ is \emph{full support} if all its entries are non-zero, equivalently, such a vector is invertible w.r.t. the Schur product.
Throughout the proofs, we may multiply a code by a full-support vector without further mention. This replaces the code by a Schur-equivalent one and preserves the dimension and minimum distance of both the code and its Schur square. In this spirit and to simplify the discourse we omit the term ``generalised'' when discussing Reed-Solomon codes since we reason up to multiplication by a full support vector.

\section{Some examples of codes with twice dimensional Schur squares}\label{sec:examples}

In this section, we provide some examples of codes that satisfy $\dim \CC^2 = 2 \dim \CC$.

\subsection{Codes from evaluations of univariate polynomials}
The first family that we give is the multiplicative analogue of the sets described in the following theorem.

\begin{theorem}[\cite{HR00}]
Suppose that $S, T \subset G$ with $|S|, |T| \geqslant 3$, and
\[
7 \leqslant |S + T| = |S| + |T| \leqslant p - 4.
\]
Then $S$ and $T$ are included in arithmetic progressions with the same difference and of respective lengths $|S| + 1$ and $|T| + 1$.
\end{theorem}

In the case $S = T$, a closer inspection shows that, up to translation and dilation in $G$, the set $S$ is an arithmetic progression with a single missing element, located either at the second or at the second last position; that is,
\[
S_1 = \{0, 2, \dots, k\}, \qquad S_2 = \{0, \dots, k - 2, k\};
\]
and the sumsets of size $2k$ are
\[
2S_1 = \{0, 2, \dots, 2k\}, \qquad 2S_2 = \{0, \dots, 2k - 2, 2k\}.
\]
Let $\vec\alpha \in \F^n$ be with distinct entries. In the multiplicative analogue of the examples above, the elements of $S_1$ and $S_2$ appear as the exponents in a geometric progression. Let $\vec\alpha \in \F^n$ have pairwise distinct entries. By convention, we assume that $\vec\alpha^0:=1$ and we define
\begin{equation}\label{eq:Examples_Di}
\DC_1 = \langle \vec\alpha^{S_1} \rangle = \langle 1, \vec\alpha^2, \dots, \vec\alpha^k \rangle, \qquad
\DC_2 = \langle \vec\alpha^{S_2} \rangle = \langle 1, \vec\alpha, \dots, \vec\alpha^{k-2}, \vec\alpha^k \rangle,
\end{equation}
where $2k \leqslant n$, the square codes are
\[
\DC_1^2 = \langle \vec\alpha^{2S_1} \rangle = \langle 1, \vec\alpha^2, \dots, \vec\alpha^{2k} \rangle, \qquad
\DC_2^2 = \langle \vec\alpha^{2S_2} \rangle = \langle 1, \vec\alpha, \dots, \vec\alpha^{2k-2}, \vec\alpha^{2k} \rangle.
\]
However, codes turn out to have a richer structure than their additive analogues. Hence, there are more codes satisfying $\dim \CC^2 = 2 \dim \CC$ than the ones of the form $\langle \vec\alpha^S \rangle$. Now, we give two other families of codes inspired by the following result of Bachoc, Couvreur, and Zémor.

\begin{theorem}[{\cite[Theorem 6.3]{BCZ18}}]\label{thm:BCZ}
Let $\F$ be an algebraically closed field, let $F$ be a function field over $\F$, and let $S \subseteq F$ be a finite-dimensional subspace such that $1 \in S$, $\dim S = k > 4$ such that $\dim S^2=2\dim S$. Then one of the followings hold
\begin{enumerate}
  \item $\F=K(x)$ for a function $x \in F$.
  A more precise classification of \cite[Theorem 8.1]{BCZ18} implies that there exist $u \in F^\times$, and $\lambda \in \F$ such that $uS$ has a basis of one of the following two forms:
  \begin{itemize}
    \item $1, x, x^2, \dots, x^{k-2}, (x + \lambda)x^{k-1}$;
    \item $1, (x + \lambda)x, (x + \lambda)x^2, \dots, (x + \lambda)x^{k-2}, (x + \lambda)x^{k-1}$.
  \end{itemize}
  \item $\F$ is an elliptic function field, and $S$ is a Riemann-Roch space.
\end{enumerate}
\end{theorem}
We define the evaluations of the two spaces given in part (1) 
\begin{align*}
\DC_3 &\coloneqq \langle 1, (\vec\alpha + \lambda)\vec\alpha, (\vec\alpha + \lambda)\vec\alpha^2, \dots, (\vec\alpha + \lambda)\vec\alpha^{k-1} \rangle,\\
\DC_4 &\coloneqq \langle 1, \vec\alpha, \vec\alpha^2, \dots, \vec\alpha^{k-2}, (\vec\alpha + \lambda)\vec\alpha^{k-1} \rangle
\end{align*}
where $\lambda\in K$ is a constant and $\vec\alpha\in \F^n$ vector with distinct entries. Then, the square codes
\begin{align*}
\DC_3^2 &= \langle 1, (\vec\alpha + \lambda)\vec\alpha, (\vec\alpha + \lambda)\vec\alpha^2, \dots, (\vec\alpha + \lambda)\vec\alpha^{2k-1} \rangle,\\
\DC_4^2 &= \langle 1, \vec\alpha, \vec\alpha^2, \dots, \vec\alpha^{2k-2}, (\vec\alpha + 2\lambda)\vec\alpha^{2k-1} \rangle
\end{align*}
have dimension $2k$ for large enough $n$.
Later, Wessel \cite[Theorem 1.6]{Wes24} proved that subspaces of function fields with dimension $k$, genus $g = 0$, and combinatorial genus $\gamma \leqslant n - 3$ are contained in a Riemann--Roch space with dimension $\leqslant k + \gamma$.

The next example is due to Liu, Luo, Wang, and Zhai \cite{Liu+25}. They give an MDS code with a Schur square twice its dimension yet with minimum distance $1$. Fix distinct $a_1, \dots, a_{n-1}, b, c \in \F$ and $\lambda \in \F$. Define
\begin{equation}\label{eq:D_5}
\DC_5 \coloneqq \bigl\{ \bigl(f(a_1), \dots, f(a_{n-1}),\ f(b) - \lambda f(c)\bigr) : \deg f < k \bigr\}.
\end{equation}
Note that puncturing in the last coordinate yields an RS code. If for any $1 \leq i_1 \leq i_2 \leq \dots \leq i_{k-1} \leq n - 1$,
\[
\prod_{i \in I} (b - a_{i_j}) - \lambda \prod_{i \in I} (c - a_{i_j}) \neq 0,
\]
then, the code is MDS. They show that the square has twice the dimension of $\DC_5$:
\[
\dim(\DC_5^2) = 2k \quad\text{and}\quad (0, \dots, 0, 1) \in \DC_5^2.
\]
The last example is elliptic codes that we discuss in detail in the next section.

\subsection{Codes from elliptic curves}
In this section we give the notations and definitions for Riemann--Roch spaces and elliptic evaluation codes. Let $F/\F$ be an algebraic function field with full constant field $\F$. We use the standard terminology of \emph{places}, \emph{valuations}, \emph{divisors}, \emph{genus} and \emph{Riemann--Roch} spaces.  We refer the reader to the book \cite{Sti09} for further details. The \emph{divisor group on $F$} is the free abelian group generated by the places of $F$. Given a function $f \in F^\times$, the \emph{divisor} of $f$ is defined as
\[
(f) \coloneqq \sum_{P \text{ place of } F} v_P(f)\, P.
\]
The divisor group is a partially ordered set. A divisor $G = \sum_i^m n_i P_i$ is called \emph{positive} if $G \geq 0$, that is if  $n_1, \dots, n_m \geq 0$. Likewise, $G \geq H$ if $G - H \geq 0$. Given a divisor $D$ of $F$, the \emph{Riemann--Roch space} $L(D)$ is defined as
\[
L(D) \coloneqq \{f \in F \mid (f) + D \geq 0\} \cup \{0\}.
\]
We denote the dimension of $L(D)$ by $\ell(D)$.

\begin{definition}[Elliptic Function Field]
An algebraic function field $F/\F$, where $\F$ is the full constant field of $F$, is said to be an \emph{elliptic function field} if the following conditions hold
\begin{enumerate}
  \item the genus of $F/\F$ is $g = 1$, and
  \item there exists a divisor $D \in \Div(F)$ with $\deg D = 1$.
\end{enumerate}
\end{definition}

By Riemann--Roch Theorem, if $A$ is a divisor of a function field $F/\F$ with genus $g$, that satisfies $\deg A \geqslant 2g - 1$, then
\[
\ell(A) = \deg A + 1 - g.
\]
Hence for elliptic function fields any divisor $D$ of degree $\geqslant 1$, {we have} $\ell(D) = \deg D$. The following theorem gives an explicit formula for the product of two Riemann--Roch spaces.

\begin{theorem}[{\cite[Theorem~6]{Mum70}}]
Let $D, D'$ be two divisors of a function field $F$ of genus $g$ over an algebraically closed field $\F$. Suppose that $\deg D \ge 2g$ and $\deg D' \ge 2g + 1$. Then
\[
L(D)L(D') = L(D + D').
\]
\end{theorem}

In the case of elliptic function fields, this theorem gives the following equality on dimensions of the Riemann--Roch spaces for divisors $G, G'$ with $\deg G, \deg G' \geqslant 3$.
\[
\dim L(G + G') = \dim L(G) + \dim L(G').
\]
Taking $G = G'$, this dimension matches with the ones in our main theorem for codes. The following is the definition of evaluation codes obtained using Riemann--Roch spaces over elliptic fields.

\begin{definition}[Elliptic Code]
Let $E/\F_q$ be an elliptic curve with rational points $P_1, \dots, P_n \in E(\F_q)$, and let
\[
D \coloneqq P_1 + \dots + P_n.
\]
Let $G$ be a divisor on $E$ whose support is disjoint from that of $D$. The \emph{elliptic code} associated with $(D, G)$ is given by the evaluation of the Riemann--Roch space $L(G)$ at the points in $D$.
\[
\CC_L(D, G) \coloneqq \bigl\{ \bigl(f(P_1), \dots, f(P_n)\bigr) \in \F_q^n \bigm| f \in L(G) \bigr\}.
\]
\end{definition}

For later use, we introduce a generalised definition of elliptic codes that allows the supports of $D$ and $G$ to intersect.

\begin{definition}[Generalised Elliptic Code]\label{def:gen-elliptic}
Let $E/\F$ be an elliptic curve, let $G$ be a divisor on $E$, and let
\[
D \coloneqq P_1 + \dots + P_n
\]
be a sum of distinct rational points of $E$. For each $i$, choose a local parameter $t_i$ at $P_i$, and set
\[
m_i \coloneqq \max\{v_{P_i}(G), 0\}.
\]
Let $\vec{v} \in (\F^\times)^n$. The elliptic code is defined as
\[
\CC_L(D, G, \vec{v}) \coloneqq \bigl\{ \bigl(v_1(t_1^{m_1} f)(P_1), \dots, v_n(t_n^{m_n} f)(P_n)\bigr) \bigm| f \in L(G) \bigr\}.
\]
\end{definition}
{One can actually prove that such a code equals $\CC_L(D, G')$ for some divisor $G'$ linearly equivalent to $G$ but, this description will be useful, in particular to get rid of the usual constraint that $D,G$ should have disjoint supports. \cite[Remark~15.3.8]{CR21}}

Observe that for a divisor $G$ of $\deg G \geqslant 3$ on an elliptic function field, we have
\[
\CC_L(D, G,\vec{v})^2 = \CC_L(D, 2G,\vec{v}^2).
\]
If $\deg D > 2\deg G$, then we get
\[
\dim \CC_L(D, G,\vec{v})^2 = 2\dim \CC_L(D, G,\vec{v}).
\]
This constitutes the fifth example of codes whose Schur square has twice the dimension. Note that there exist MDS elliptic codes, see \cite[Example 46]{CR21} and \cite[\S4.4.2]{TVN07}.

\section{Non-MDS regime: proof of Theorem B}

In this section, we treat the case where $\CC^2$ fails to be MDS and ``MDS-1''. That is to say when its minimum distance $d$ is strictly below $n-k$. We start with the following lemma, which shows that for a non-MDS code one can puncture at suitably chosen coordinates so that the dimension drops.

\begin{lemma}\label{lem:punc-drop}
Let $\CC \subseteq \F_q^n$ be a linear code with dimension $k$ and minimum distance $d$. Then there exists a set of coordinates $I \subseteq \{1, \dots, n\}$ with $|I| = n - d$ such that the punctured code $\punc(\CC, I)$ has dimension $k - 1$.
\end{lemma}

\begin{proof}
Choose $c \in \CC$ with $\wt(c) = d$ and set $I = [1, n] \setminus \supp(c)$. By \cite[Theorem 1.5.7(iii)]{HP03}, deleting the coordinates in $\supp(c)$ gives a code of dimension $k - 1$. This code is $\punc(\CC, I)$.
\end{proof}

We will also make use of the following theorem from \cite{MZ15}.

\begin{theorem}[{\cite[Theorem~23]{MZ15}}]\label{thm:MZ}
Assume that $\CC, \DC$ are MDS codes with $\dim \CC, \dim \DC \geqslant 2$ and $\dim \CC\DC \leqslant n - 2$. If
\[
\dim \CC\DC = \dim \CC + \dim \DC - 1,
\]
then $\CC$ and $\DC$ are generalised Reed--Solomon codes with the same evaluation vector.
\end{theorem}

We are now ready to prove Theorem~B.

\begin{proof}[Proof of Theorem~B]
Since $\CC^2$ is assumed to be non MDS, by \ref{lem:punc-drop}, there exists a puncturing of $\CC^2$ on a set $I$ with $|I| = n - d$ and $\dim(\punc(\CC^2, I)) = 2k - 1$. As $\CC$ is MDS and $|I| = n - d \geq 2k + 1 \geq k$, the punctured code $\CC' \coloneqq \punc(\CC, I)$ is an MDS code of dimension $k$. We note that puncturing commutes with squaring, hence we get
\[
\punc(\CC^2, I) = (\punc(\CC, I))^2 = (\CC')^2.
\]
Note that, thanks to Assumption~\eqref{eq:dminB}, the dimension hypothesis of Theorem~\ref{thm:MZ} holds true
\[
\dim(\CC'^2) = 2k - 1 \leqslant (n - d) - 2.
\]
Hence, $\CC' = \punc(\CC, I)$ is a generalised Reed--Solomon code by Theorem \ref{thm:MZ}.
\end{proof}

Note that the code $\DC_5$ in \eqref{eq:D_5} has the square code $\DC_5^2$ with minimum distance $1$. The puncturing $\punc(\DC_5, \{n\})$ of the code is Reed--Solomon as claimed in Theorem~B.

\section{Setting of the proof of Theorem A}\label{sec:setting}

In the present section we setup elements that will be necessary for the proof of Theorem~A. In particular, we introduce a $2$-dimensional code $\AC$ which will be crucial all along the proofs to follow. This small code can be regarded as a multiplicative analogue of the atoms introduced by Hamidoune \emph{et al.} in \cite{HSZ08}. The forthcoming strategy will consist in working with punctured version of $\CC$ of lengths $2k+2$ or $2k+3$ and the related codes $\AC, \BC$ that are introduced in Section~\ref{ss:A_B}. Next, in Section~\ref{ss:unpuncturing} we give a framework to ``lift'' structural properties from the punctured version of $\CC$ to $\CC$ itself.

From now on, we assume that $k \geq 6$ and that both $\CC$ and $\CC^2$ to be MDS.

\subsection{Puncturing $\CC$ and the codes $\AC$ and $\BC$}\label{ss:A_B}

\begin{lemma}\label{lem:setting}
Let $\CC \subseteq \F^n$ be a full-support MDS code such that $\CC^2$ is also MDS, 
\[
\dim(\CC) = k \quad\text{and}\quad \dim(\CC^2) = 2k.
\]
Then there exist a puncturing $\CC_1$ of $\CC$ of length $2k + 2$, and MDS codes $\AC \subseteq \BC_1 \subseteq \F^{2k+2}$ such that
\begin{equation}\label{eq:AC-BC}
\dim(\AC\CC_1) = k + 2 \quad\text{and}\quad \dim(\BC_1\CC_1) = k + 3.
\end{equation}
Moreover, both $\AC\CC_1$ and $\BC_1\CC_1$ are MDS.
\end{lemma}

\begin{proof}
Define
\[
\CC_1 \coloneqq \punc(\CC, [1, 2k + 2]) \subseteq \F^{2k+2} \quad\text{and}\quad \CC_2 \coloneqq \punc(\CC, [1, 2k + 3]) \subseteq \F^{2k+3}.
\]
From Proposition~\ref{prop:punct_MDS}, both $\CC_1$ and $\CC_2$ are MDS codes, since they are puncturings of the MDS code $\CC$. We define
\begin{equation}\label{eq:def_AB}
\AC \coloneqq {(\CC_1^2)}^\perp \subseteq \F^{2k+2} \quad\text{and}\quad \BC_2 \coloneqq {(\CC_2^2)}^\perp \subseteq \F^{2k+3}.
\end{equation}
Similarly, $\CC_2^2$ is MDS as a puncturing of the MDS code $\CC^2$ and hence so is $\BC_2$ as the dual of an MDS code. Next,
by Lemma~\ref{lem:schur_and_duals}, we get $(\BC_2\CC_2)^\perp \supseteq \CC_2$ or, equivalently, $\BC_2 \CC_2 \subseteq \CC_2^{\perp}$. This inclusion gives an upper bound on the dimension of $\BC_2 \CC_2$ while Proposition~\ref{prop:Randriam_CD} yields a lower bound:
\begin{equation}\label{eq:BC2-bounds}
k + 2 \leqslant \dim(\BC_2\CC_2) \leqslant (2k + 3) - k = k + 3.
\end{equation}
If the lower bound is attained, then by Theorem~\ref{thm:MZ}, the code $\CC_2$ must be a Reed--Solomon code, and hence $\dim \CC_2^2 = 2k - 1$. This is a contradiction, because by Equation~\eqref{eq:punc-distrib}, and by the injectivity of puncturing on the MDS code $\CC^2$, we have
\[
\dim(\CC^2) = \dim(\punc(\CC^2, [1, 2k + 3])) = \dim(\CC_2^2) = 2k.
\]
Hence, we deduce that the upper bound in Equation~\eqref{eq:BC2-bounds} is obtained, that is $\dim(\BC_2\CC_2) = k + 3$. Note also that $\BC_2\CC_2 \subseteq \F^{2k+3}$ is an MDS code, since it is the dual of the MDS code $\CC_2$. Similarly, we deduce that
\[
\dim(\AC\CC_1) = k + 2,
\]
and $\AC\CC_1 \subseteq \F^{2k+2}$ is an MDS code. Observe that, by Remark~\ref{rem:duality}, $\AC = \shrt(\BC, [1, 2k + 2])$.
Define
\[
\BC_1 \coloneqq \punc(\BC, [1, 2k + 2]).
\]
Then, since $\BC_2\CC_2 = \CC_2^\perp$ is an MDS code, we have
\[
\dim(\BC_1\CC_1) = \dim(\punc(\BC_2\CC_2, [1, 2k + 2])) = k + 3.
\]
Being the puncturing of $\BC_2\CC_2$, the code $\BC_1 \CC_1$ is MDS.  Hence $\AC, \BC_1, \CC_1$ satisfy the equalities in Equation~\eqref{eq:AC-BC},  proving the lemma.
\end{proof}

\subsection{Back to the original code, unpuncturing}\label{ss:unpuncturing}
Once we will have obtained some structural properties on the puncturing of $\CC$, we need to lift them to the genuine $\CC$. This will be done using a notion we called \emph{unpuncturing} and which was already used in \cite[Lemma~26]{MZ15}. This is based on the following statement which will permit to say that any quadratic relations satisfied by codewords of the puncturing of $\CC$ ``extend'' to $\CC$. 

\begin{proposition}\label{prop:unpuncturing}
    Let $\CC \subset \F^n$ and $I \subset [1,n]$. Suppose that 
    \[\dim\punc(\CC, I) = \dim \CC \quad \text{and} \quad \dim \punc(\CC, I)^2 = \dim \CC^2.
    \]
    Denote by $\pi : \F^n \rightarrow \F^{|I|}$ the corresponding puncturing map.
    Let $\vec{u}_1, \dots, \vec{u}_\ell$ be elements of $\CC$ and suppose that for some homogeneous quadratic form $Q = \sum_{i,j} q_{ij}X_i X_j \in \F[X_1, \dots , X_\ell]$, we have
    \begin{equation}\label{eq:quadratic_relation}
    Q(\pi(\vec{u}_1), \dots , \pi(\vec{u}_\ell))) = \sum_{1 \leq i \leq j \leq \ell}
    q_{ij} \pi(\vec{u}_i) \pi(\vec{u}_j) = 0,
    \end{equation}
    then $Q(\vec{u}_1, \dots, \vec{u}_\ell) = 0$.
\end{proposition}

\begin{proof}
    Take, $\vec{c}_1, \dots, \vec{c}_k$ a basis of $\CC$. It is sufficient to prove the result for quadratic relations between the $\vec{c}_i$'s. Indeed, for any quadratic relation of the form \eqref{eq:quadratic_relation}, expressing the $\vec{u}_i$'s as
    linear combinations of the $\vec{c}_i$'s yields a quadratic relation between the $\vec{c}_i$'s. Note that the assumption $\dim \CC = \dim \punc(\CC, I)$ entails that
    $(\pi(\vec{c}_1), \dots, \pi(\vec{c}_k))$ is a basis of $\punc(\CC, I)$.

    Denote by ${\F[X_1, \dots, X_k]}_2$ the space of homogeneous quadratic forms
    in $k$ variables. Then, 
    \[\CC^2 = \left\{Q(\vec{c}_1, \dots, \vec{c}_k) ~:~ Q \in {\F [X_1, \dots, X_k]}_2\right\}.\]
    Similarly, 
    \[\punc (\CC, I)^2 = \left\{Q(\pi(\vec{c}_1), \dots, \pi(\vec{c}_k)) ~:~ Q \in {\F [X_1, \dots, X_k]}_2\right\} \]
    Define 
    \[I_2(\CC) \coloneqq \{Q \in {\F [X_1, \dots, X_k]}_2 ~:~ Q(\vec{c}_1, \dots, \vec{c}_k) = 0\}\]
    and $I_2(\punc(\CC,I))$ is a similar way (replacing $\vec{c}_i$'s by $\pi(\vec{c}_i)$'s). The puncturing map induces a natural inclusion
    \begin{equation}\label{eq:incl_quadratic_relations}
        I_2(\CC) \subset I_2(\punc(\CC, I)).
    \end{equation}
    Indeed any quadratic relation satisfied by the $\vec{c}_i$'s automatically induces a quadratic relation satisfied by their puncturings.
    Next, we see that 
    \[\CC^2 \simeq {\F[X_1, \dots, X_k]}_2 / I_2(\CC) \quad \text{and}\quad
      \punc(\CC, I)^2 \simeq {\F[X_1, \dots, X_k]}_2 / I_2(\punc(\CC, I)).
    \]
    Since $\dim \CC^2 = \dim \punc(\CC, I)^2$, and thanks to \eqref{eq:incl_quadratic_relations}, we deduce that $I_2 (\CC) = I_2 (\punc(\CC, I))$.
\end{proof}

\section{The products involving 2-dimensional spaces}

In this section, we analyze Schur products of the form $\AC\CC$ when $\AC$ is $2$-dimensional MDS code and the product has the near-extremal dimension
\[
\dim(\AC\CC) = \dim(\CC) + 2,
\]
under the assumptions $\dim(\CC) > 1$ and $\dmin(\CC) > 1$. This $2$-dimensional extremal case is the basic building block used later in the analysis of products involving $3$-dimensional spaces. The outcome is that $\CC$ decomposes as a sum of two GRS codes with the same evaluation vector. The following lemma taken from \cite{MZ15} plays the role of a building block in classifying MDS codes $\CC, \DC$ with $\dim \CC, \dim \DC \geqslant 2$ and such that
\[
\dim \CC\DC = \dim \CC + \dim \DC - 1.
\]

\begin{lemma}[{\cite[Lemma~25]{MZ15}}]\label{lem:MZ25}
Let $\CC \subseteq \F^n$ be a full support code with $\dmin(\CC) > 1$ and $\dim(\CC) = k > 1$. Assume there exists a $2$-dimensional MDS code $\AC = \RS_2(\vec\alpha)$ for some $\vec\alpha \in \F^n$,
\[
\dim(\AC\CC) = \dim(\CC) + 1 \leqslant n - 1
\]
Then $\CC = \vec{g}\RS_k(\vec\alpha)$ for some $\vec{g} \in \CC$.
\end{lemma}

\subsection{A fundamental decomposition}
Here we prove a statement that will be crucial in the following, which shows that 
our code $\CC$, despite not being a Reed--Solomon code should be a direct sum of two Reed--Solomon codes with the same evaluation sequence $\vec\alpha$. For instance the code $\DC_1 = \langle 1, \vec\alpha^2, \dots, \vec\alpha^k \rangle$ in \eqref{eq:Examples_Di} is not Reed--Solomon since it ``misses'' $\vec\alpha$ but can be written as the direct sum:
\begin{equation}\label{eq:decomp_DC1}\DC_1 = \langle 1 \rangle \oplus \langle \vec\alpha^2 , \dots, \vec\alpha^k \rangle =
\RS_1(\vec\alpha) \oplus \vec\alpha^2 \RS_{k-2}(\vec\alpha).
\end{equation}

\begin{remark}\label{rem:non_uniqueness_of_decomp}
    Take note that the decomposition of $\CC$ into a direct sum of two Reed--Solomon
    codes has no reason to be unique. For instance, reconsidering the code $\DC_1$ in \eqref{eq:Examples_Di}, in addition to the decomposition \eqref{eq:decomp_DC1}, 
    the code $\DC_1$ could also split as:
    \[
    \DC_1 = \left\{
    \begin{array}{cc}
         \RS_{\frac{k}{2}+1}(\vec\alpha^2) \oplus \vec\alpha^3 \RS_{\frac{k}{2}-1} (\vec\alpha^2) & \text{if}\ k\ \text{is even} \\
         \RS_{\frac{k+1}{2}}(\vec\alpha^2) \oplus \vec\alpha^3 \RS_{\frac{k-1}{2}} (\vec\alpha^2) & \text{if}\ k\ \text{is odd.} 
    \end{array}
    \right.
    \]
\end{remark}

To prove the main statement Proposition~\ref{prop:decomp} to follow, we first need the following classical lemma that we prove for the sake of convenience.

\begin{lemma}\label{lem:MDS_dim2}
    An MDS code $\DC$ of dimension $2$ is a Reed--Solomon code $\vec{v}\RS_{2}(\vec{\alpha})$ such that $\vec{\alpha}$ has distinct nonzero entries.
\end{lemma}

\begin{proof}
Replacing $\DC$ by $\vec\gamma^{-1}\DC$ for some $\vec\gamma \in \DC$ of weight $n$ (such a $\vec\gamma$ exists due to the MDS property), one
can assume that the all-one codeword $1$ is in $\DC$.
    Let $\vec\alpha$ be any vector of $\DC$ non collinear to $1$, then $\vec\alpha$ should have distinct entries since otherwise, some nonzero linear combination of $\vec\alpha$ and $1$ would have weight $\leq n-2$, which contradicts the MDS property. Similarly, one can replace $\vec{\alpha}$ by some linear combination with the all-one codeword to get a vector with only nonzero entries.
    Consequently,
    $\DC = \langle 1, \vec\alpha \rangle = \RS_{2}(\vec\alpha)$.
\end{proof}

\begin{remark}
Take note that the proof of Lemma~\ref{lem:MDS_dim2} uses the hypothesis that the
ground field $\F$ is infinite. The existence of such an $\vec{\alpha}$ with nonzero entries is unclear in the finite field setting.
\end{remark}

\begin{proposition}\label{prop:decomp}
Let $\CC \subseteq \F^n$ be a code with $\dim \CC \geqslant 2$ and $\dmin(\CC) > 1$. Assume there exists a $2$--dimensional MDS code $\AC = \RS_2(\vec\alpha) \subseteq \F^n$ for some $\vec\alpha \in \F^n$ with distinct nonzero entries such that
\[
\dim \AC\CC = \dim \AC + \dim \CC.
\]
Then,
\begin{equation}\label{eq:direct_sum_decomp}
\CC = \vec{f}\RS_s(\vec\alpha) \oplus \vec{h}\RS_t(\vec\alpha)
\end{equation}
where
\begin{enumerate}[label=(\roman*)]
  \item\label{item:i} $s + t = \dim(\CC)$,
  \item\label{item:ii} $w(\vec{f}) \geqslant s + 1$, and $w(\vec{h})  \geqslant t + 1$,
  \item\label{item:iii} $\vec{f}\RS_{s+1}(\vec\alpha) \cap \vec{h}\RS_{t+1}(\vec\alpha) = \{0\}$.
\end{enumerate}
\end{proposition}

\begin{proof}
The assumption on the dimension of $\AC\CC = \CC + \vec\alpha \CC$ implies that
\begin{align}
\dim \AC\CC &= \dim \vec\alpha \CC + \dim \CC - \dim(\vec\alpha \CC \cap \CC) \label{eq:dimAC}\\
\dim \CC + 2 &= 2\dim \CC - \dim(\vec\alpha \CC \cap \CC). \notag
\end{align}
Defining 
\begin{equation}\label{eq:CC'}\CC' \coloneqq (\vec\alpha \CC \cap \CC),
\end{equation}
we get $\dim \CC' = \dim \CC - 2$. We will proceed by induction on $\dim\CC$. The odd and even dimensional codes require different base cases. We start with the odd one.

\medskip\noindent\textbf{Odd Dimension.} \emph{The base case $k = 3$.} In this case, $\dim \CC' = 1$. Take $\vec{f}' \in \CC'\setminus \{0\}$. As $\vec{f}' \in \vec\alpha \CC$, there exists $\vec{f} \in \CC$ such that $\vec{f}' = \vec\alpha \vec{f}$. As $\dmin(\CC) > 1$, $w( \vec{f}) > 1$. As $\vec\alpha$ has distinct entries, $\vec{f}$ and $\vec\alpha \vec{f}$ are linearly independent and  there exists $\vec{h} \in \CC$ that completes $(\vec{f}, \vec\alpha \vec{f})$ into a basis. That is to say $\CC = \vec{f}\RS_2(\vec\alpha) \oplus \vec{h}\RS_1(\vec\alpha)$.
{Since $\dmin (\CC) > 1$ we deduce that $w (\vec{h}) \geq 2$. Similarly, $w(\vec{f}) \geq 3$ since otherwise $\vec{f} \RS_2(\vec\alpha)$ would be a code with a support of length $\leq 2$ and dimension $2$ and such a code would contain elements of weight $1$. This proves that \ref{item:ii} holds.} {Property~\ref{item:iii} follows} from the fact that $\dim \AC\CC ={k+2 =} 5$.

Now, assume the lemma holds for any code of dimension $k_0 < k$. As $\AC$ is MDS, we can apply the equivalent of Cauchy--Davenport for codes, that is {Proposition~\ref{prop:Randriam_CD}}, and get
\[
\dim(\AC\CC') \geqslant \dim \AC + \dim \CC' - 1 = k - 1.
\]
On the other hand, by the inclusion $\AC\CC' \subseteq \vec\alpha \CC$ we have
\[
\dim(\AC\CC') \leqslant \dim(\vec\alpha \CC) = k.
\]
Hence there are two cases depending on the dimension of $\AC \CC'$. 

\medskip

\emph{Case 1: If $\dim(\AC\CC') = k - 1$,} then, by Lemma~\ref{lem:MZ25},
\(
\CC' = \vec{f}'\RS_{k-2}(\vec\alpha)
\)
for some $\vec{f}' \in \F^n$. We have $w( \vec{f}') \geq k - 1$, because $\dim \AC \CC' = k - 1$. Since $\vec{f}' \in \CC' = \vec\alpha \CC \cap \CC$, there exists $\vec{f} \in \CC$ such that $\vec{f}' = \vec\alpha \vec{f}$. The set
\begin{equation}\label{eq:basis-f}
\{\vec{f},\ \vec{f}' = \vec{f} \vec\alpha,\dots,\ \vec{f}'\vec\alpha^{k-3} = \vec{f}\vec\alpha^{k-2}\}
\end{equation}
is linearly independent because $w(\vec{f}) \geq k - 1$ and $\vec\alpha$ has distinct entries. Taking $\vec{h} \in \CC \setminus \vec{f}\RS_{k-1}(\vec\alpha)$ we get:
\[
\CC = \vec{f}\RS_{k-1}(\vec\alpha) \oplus \vec{h}\RS_1(\vec\alpha).
\]
Suppose that $w(\vec{f}) = k-1$, then $\vec{f}\RS_{k-1}(\vec\alpha)$ would be a code isomorphic to $\F^{k-1}$ extended with zero entries and hence would contain words of weight $1$. A contradiction since $\dmin (\CC) > 1$. Thus, $w(\vec{f})\geq k$. The same minimum distance argument immediately gives $w(\vec{h}) \geq 2$. Thus Property~\ref{item:ii} holds.
Property~\ref{item:iii} follows from the fact that $\dim \AC\CC = \dim \CC + 2$.

\medskip

\emph{Case 2: If $\dim(\AC\CC') = k$.} Applying the induction hypothesis to $\CC'$, we get
\[
\CC' = \vec{f}'\RS_s(\vec\alpha) \oplus \vec{h}'\RS_t(\vec\alpha)
\]
where $s + t = k - 2$. Similar to the previous case, there exist $\vec{f}, \vec{h} \in \CC$ such that $\vec{f}' = \vec\alpha \vec{f}$, $\vec{h}' = \vec\alpha \vec{h}$ because $\vec{f}', \vec{h}' \in \CC' = \CC \cap \vec\alpha \CC$. We will show that
\begin{equation}\label{eq:expected_decomp_CC}
\CC = \vec{f}\RS_{s+1}(\vec\alpha) \oplus \vec{h}\RS_{t+1}(\vec\alpha).
\end{equation}
By our assumption $\dim(\AC\CC') = k$, using the basis $( \vec{f}', \vec{f}'\vec\alpha, \dots, \vec{f}'\vec\alpha^{s-1}, \vec{h}', \vec{h}'\vec\alpha, \dots, \vec{h}'\vec\alpha^{t-1})$ of $\CC'$, one can write
\begin{eqnarray}
\nonumber \AC\CC' & = & \langle \vec{f}', \vec{f}'\vec\alpha, \dots, \vec{f}'\vec\alpha^s, \vec{h}', \vec{h}'\vec\alpha, \dots, \vec{h}'\vec\alpha^t \rangle\\
\nonumber       & = & \vec{f}' \RS_{s+1}(\vec\alpha) + \vec{h}' \RS_{t+1}(\vec\alpha)\\
       & = & \vec{f} \vec\alpha \RS_{s+1}(\vec\alpha) + \vec{h} \vec\alpha \RS_{t+1}(\vec\alpha). \label{eq:ACprime-basis}
\end{eqnarray}
By induction, \ref{item:iii} holds for $\CC'$ and hence the above sum is direct. Moreover, since $\AC \CC' \subseteq \vec\alpha \CC$ and $\dim \AC \CC' = \dim \vec\alpha\CC = k$, using the hypothesis that $\vec{\alpha}$ has nonzero entries, we deduce that $\vec\alpha^{-1} \AC \CC' = \CC$ and deduce from \eqref{eq:ACprime-basis} the expected \eqref{eq:expected_decomp_CC}.
Again,  \ref{item:ii} to \ref{item:iii} follow from the assumptions on $\dmin(\CC)$, $\dim \CC$ and $\dim \AC\CC$.

This concludes the proof for odd dimensions. 

\medskip\noindent\textbf{Even dimension.} \emph{The base case $k = 4$.} In this case $\dim \CC' = 2$. Take $\vec{f}', \vec{h}' \in \CC'$. As $\vec{f}', \vec{h}' \in \vec\alpha \CC$, there exist $\vec{f}, \vec{h} \in \CC$ such that $\vec{f}' = \vec\alpha \vec{f}$ and $\vec{h}' = \vec\alpha \vec{h}$. Since $\dmin(\CC) > 1$, $w(\vec{f}), w( \vec{h}) > 1$. We note that
\[
\CC \supseteq \langle \vec{f}, \vec\alpha \vec{f}, \vec{h}, \vec\alpha \vec{h} \rangle.
\]
If the space on the right is $4$ dimensional, then this is indeed an equality, and we have $\CC = \vec{f}\RS_2(\vec\alpha) \oplus \vec{h}\RS_2(\vec\alpha)$, as desired. Otherwise, it means there exist constants $\lambda_1, \dots, \lambda_4$ such that
\[
(\lambda_1 \vec{f} + \lambda_2 \vec{h})\vec\alpha = \lambda_3 \vec{f} + \lambda_4 \vec{h}.
\]
One of $\lambda_1$ and $\lambda_2$ is nonzero, without loss of generality assume $\lambda_1 \neq 0$. By the change of variable $\vec{f} \leftarrow \lambda_1 \vec{f} + \lambda_2 \vec{h}$,
we get
\[
\vec{f}\vec\alpha = \lambda_3' \vec{f} + \lambda_4' \vec{h}.
\]
Note that as $w(\vec{f}) \geq \dmin(\CC) > 1$, we have $\vec{f}(\vec\alpha - \lambda_3') \neq 0$, hence $\lambda_4' \neq 0$. We make another change of the variables $\vec{h} \leftarrow \lambda_3'\vec{f} + \lambda_4' \vec{h}$, so that
\[
\vec{f}\vec\alpha = \vec{h}.
\]
Hence in the case $\dim\langle \vec{f}, \vec\alpha \vec{f}, \vec{h}, \vec\alpha \vec{h} \rangle \leqslant 3$, we have (possibly after a change of variables),
\[
\CC' = \langle \vec{f}\vec\alpha, \vec{h}\vec\alpha \rangle = \langle \vec{h}, \vec{h}\vec\alpha \rangle.
\]
In this case, $\CC \supseteq \langle \vec{f}, \vec\alpha \vec{f} = \vec{h}, \vec\alpha^2 \vec{f} = \vec{h}\vec\alpha \rangle = \vec{f}\RS_3(\vec\alpha)$. Hence $\CC = \vec{f}\RS_3(\vec\alpha) \oplus \vec{f}''\RS_1(\vec\alpha)$ for some vector $\vec{f}''$ that completes the basis. The rest of the proof works the same as in the odd case.
\end{proof}
\begin{corollary}\label{cor:w(f)}
Let
$$
\CC = \vec{f}\RS_s(\vec\alpha) \oplus \vec{h}\RS_t(\vec\alpha)
$$
be an MDS code. Then, we have
\begin{align}
\label{eq:w(f)} w(\vec{f}) &\geqslant n - t.
\end{align}
\end{corollary}
\begin{proof}
        Since $\CC$ is MDS, it has minimum distance $n - (k - 1)$. Moreover, there exists $\vec{c} \in \vec{f}\RS_s(\vec\alpha) \subseteq \CC$ with Hamming weight $w(\vec{f}) - (s - 1)$. This gives
\begin{align*}
\nonumber w(\vec{f}) - (s - 1) &\geqslant n - (k - 1)\\
\label{eq:w(f)} w(\vec{f}) &\geqslant n - t.
\end{align*}
\end{proof}
\section{Summary}\label{subsec:summary}
Note that Proposition~\ref{prop:decomp} does not assume that $\CC$ is MDS. Indeed, under that assumption, we recover further details on the structure of $\CC$ as we list in the sequel.
Here, we summarise the constraints on codes that contain a generalised Reed--Solomon code. Assume that $\CC$ is a full-support MDS code such that
\[
\CC = \vec{f}\RS_s(\vec\alpha) \oplus \vec{h}\RS_t(\vec\alpha)
\]
where $s \geqslant t$. As $\CC$ is full support, $\Supp \vec{f} \cup \Supp \vec{h} = [1,n]$. By replacing $\vec{h}$ with a linear combination $\vec{h} + \lambda \vec{f}$ if needed, we can assume that $\vec{h}$ is full support. Then replacing $\CC$ by $\vec{h}^{-1} \CC$ we get
\[\CC = \vec{f} \RS_s(\vec\alpha) \oplus \RS_t(\vec\alpha).\]

\begin{figure}[H]
\centering
\begin{tikzpicture}[
  scale=0.40,
  mymatrix/.style={
    matrix of math nodes,
    nodes in empty cells,
    row sep=0.6ex,
    column sep=0.8em,
    nodes={
      text width=4em,
      align=center,
      inner xsep=0pt
    },
    column 3/.style={nodes={text width=1.5em}},
    column 6/.style={nodes={text width=1.5em}},
    column 8/.style={nodes={text width=2.7em}},
    left delimiter=(,
    right delimiter=)
  }
]

\matrix (B) [mymatrix] at (0,0) {
  \beta_1  & \beta_2  & & \cdots & & & \beta_n  & \beta_{n+1} \\
  1        & 1        & & \cdots & & & 1        & 0 \\
  \alpha_1 & \alpha_2 & & \cdots & & & \alpha_n & 0 \\
};

\node[left=1em of B.west] {$\BC\simeq$};

\matrix (M) [mymatrix,anchor=north west]
  at ([yshift=-8.2em]B.south west) {
  1 & 1 & \cdots & 1 & 1 & \cdots & 1 \\
  \alpha_1 & \alpha_2 & \cdots &
    \alpha_w & \alpha_{w+1} & \cdots & \alpha_n \\
  \vdots & \vdots & \ddots &
    \vdots & \vdots & \ddots & \vdots \\
  \alpha_1^{t-1} & \alpha_2^{t-1} & \cdots &
    \alpha_w^{t-1} & \alpha_{w+1}^{t-1} &
    \cdots & \alpha_n^{t-1} \\
  f_1 & f_2 & \cdots & f_w & 0 & \cdots & 0 \\
  f_1\alpha_1 & f_2\alpha_2 & \cdots &
    f_w\alpha_w & 0 & \cdots & 0 \\
  \vdots & \vdots & \ddots &
    \vdots & \vdots & \ddots & \vdots \\
  f_1\alpha_1^{s-1} & f_2\alpha_2^{s-1} & \cdots &
    f_w\alpha_w^{s-1} & 0 & \cdots & 0 \\
};

\node[left=1em of M.west] {$\CC_1\simeq$ };

\coordinate (GL)  at (M-1-1.west);
\coordinate (GW)  at (M-1-4.east);
\coordinate (GN)  at (M-1-7.east);
\coordinate (GNP) at (B-1-8.east);

\begin{scope}[on background layer]
  \fill[olivedrab!30,rounded corners]
    (GL |- B-2-1.north)
    rectangle
    (GN |- B-3-7.south);

  \fill[oblue!25,rounded corners]
    (GL |- M-1-1.north)
    rectangle
    (GW |- M-8-4.south);
\end{scope}

\foreach \barTop/\barBottom/\barRight/\barText in {
  0.05/0.27/GNP/{[1,2k+3]},
  0.33/0.55/GN/{[1,2k+2]},
  0.61/0.83/GW/{\operatorname{supp}(\vec{f})}
} {
  \coordinate (YT) at ($(B.south)!\barTop!(M.north)$);
  \coordinate (YB) at ($(B.south)!\barBottom!(M.north)$);

  \fill[gray!30,rounded corners]
    (GL |- YT)
    rectangle
    (\barRight |- YB);

  \node at ($(GL |- YT)!0.5!(\barRight |- YB)$)
    {\tiny $\barText$};
}

\end{tikzpicture}
\caption{Generator matrices of $\BC$ (top)
and $\CC_1$ (bottom).
The green submatrix generates $\AC$.}
\label{figure1}
\end{figure}

In the sequel, based on the previous results, we complete the characterisation of $\CC$. Recall that our target is Theorem~B which separates two cases: either $\CC$ has codimension $1$ in a Reed-Solomon code or $\CC$ is an algebraic geometry code from an elliptic curve. In practice, this dichotomy leads to two distinct behaviours that we will refer to as \emph{the intersecting case} and the non \emph{non intersecting case}:
\begin{itemize}
    \item \emph{Intersecting case:} $\vec{f} \RS_{s+3}(\vec\alpha) \cap \RS_{t+3}(\vec\alpha) \neq 0$.
    \item \emph{Non intersecting case:}  $\vec{f} \RS_{s+3}(\vec\alpha) \cap \RS_{t+3}(\vec\alpha) = 0$.
\end{itemize}
Let us conclude with a couple of remarks.
\begin{remark}
    The non intersecting case can be reformulated as $\dim \AC^3 \CC = \dim \CC +6$. This also entails that $\dim \AC^2 \CC = \dim \CC + 4$.
\end{remark}
\begin{remark}
    Regarding the intersecting case, we will further be able to prove that 
    the intersecting case actually entails an intersection at a lower degree,
    \emph{i.e.} in such a case $\vec{f}\RS_{k+2}(\vec\alpha) \cap \RS_{t+2}(\vec\alpha) \neq 0$ and hence that $\dim \AC^2 \CC = \dim \CC +3$.
\end{remark}

\section{The intersecting case}\label{sec:intersecting}
In the present section, we reason on the puncturing $\CC_1$ of $\CC$ of length $2k+2$ as it was defined in Section~\ref{sec:setting} and the code $\AC$ refers to as the code introduced in \eqref{eq:def_AB}. To keep light notation we denote the punctured code as $\CC$ omitting the subscript $\CC_1$. We emphasize that here, \textbf{the code $\CC$ denotes a code of length} $2k+2$.
Recall that we assume $k\ge 6$ and $\F$ is algebraically closed.

We fix a decomposition 
\begin{align*}\CC =\vec{f}\RS_{s}(\vec\alpha)\oplus\RS_t(\vec\alpha)  \subset \F^{2k+2}\label{eq:intersecting}\end{align*}
such that 
\begin{equation*}\vec{f}\RS_{s+3}(\vec\alpha) \cap \RS_{t+3}(\vec\alpha) \neq \{0\},
\end{equation*}
or equivalently,
\begin{equation}\label{eq:dimAC_less_than_k+5}
\dim(\AC^3\CC) \leq k + 5 \quad \text{where}\quad \AC = \RS_{2}(\vec{\alpha}).
\end{equation}
 We treat the cases $t \geq 2$ and $t = 1$ separately.
We show that the case $t\geq2$ cannot occur, and we give a characterization for the intersecting codes with $t=1$.

We will also use a notation that will be useful in the sequel.
\begin{notation}\label{nota:deg_poly}
   In what follows, to help the reader, whenever we consider a polynomial $P \in \F[x]$ whose degree is known to be less than or equal to some bound $\ell$, we denote the upper bound on the degree as a subscript. Hence, when writing ``$P_\ell$'' we mean ``$P$ a polynomial such that $\deg P \leq \ell$''.
\end{notation}

\subsection{In the intersecting case \texorpdfstring{$t \geq 2$}{t >= 2} never holds}

First, we will show that there is a stronger intersection.

\begin{proposition}\label{prop:stronger}
Assume that $t \geq 2$ and
\begin{equation}\label{eq:intersect+3}
\vec{f}\RS_{s+3}(\vec\alpha) \cap \RS_{t+3}(\vec\alpha) \neq \{0\}.
\end{equation}
Then,
\begin{equation}\label{eq:intersect+2}
\vec{f}\RS_{s+2}(\vec\alpha) \cap \RS_{t+2}(\vec\alpha) \neq \{0\}.
\end{equation}
\end{proposition}

\begin{proof}
Assume, for a contradiction, that \eqref{eq:intersect+2} does not hold \emph{i.e.} 
\begin{equation}\label{eq:contrary+2}
\vec{f}\RS_{s+2}(\vec\alpha) \cap \RS_{t+2}(\vec\alpha) = \{0\}.    
\end{equation}
By Lemma~\ref{lem:schur_and_duals} and the definition of $\AC$ in Equation~\eqref{eq:def_AB}, we deduce that $\AC \CC \subseteq \CC^\perp$. Next, since $\CC$ is assumed here to have length $2k+2$ and dimension $k$, we deduce that both $\AC \CC$ and $\CC^\perp$ have the same dimension and hence
\begin{equation}\label{eq:AC=Cperp}
\AC\CC = \CC^{\perp}.
\end{equation}
Moreover, from Proposition~\ref{prop:cond}, we have
\[
\Cond(\AC^2, \CC) = {(\AC^2\CC^\perp)}^\perp = {(\AC^2(\AC\CC))}^\perp = {(\AC^3\CC)}^\perp.
\]
Since the length is $2k + 2$, this gives
\begin{equation}\label{eq:dimCond}
\dim\Cond(\AC^2, \CC) = 2k + 2 - \dim(\AC^3\CC) \geq 2k + 2 - (k + 5) = k - 3,
\end{equation}
where the inequality in the middle comes from \eqref{eq:dimAC_less_than_k+5}.

On the other hand, since $1 \in \AC^2$, we have $\Cond(\AC^2, \CC) \subseteq \CC$. Let $\vec{c} \in \Cond(\AC^2, \CC)$. Since $\vec{c} \in \CC$, we may write
\[
\vec{c} = \vec{f}P_{s-1}(\vec\alpha) + Q_{t-1}(\vec\alpha),
\]
for some polynomials $P_{s-1}$ and $Q_{t-1}$ with  respective degrees $\leq s-1$ and $\leq t-1$ (following Notation~\ref{nota:deg_poly}).
Moreover, since $\AC^2 = \langle 1, \vec\alpha, \vec\alpha^2 \rangle$ and $\vec{c} \in \Cond(\AC^2, \CC)$, we have $\vec\alpha^2 \vec{c} \in \CC$. Thus, we get
\[
\vec\alpha^2 \vec{c} = \vec{f}\vec\alpha^2 P_{s-1}(\vec\alpha) + \vec\alpha^2 Q_{t-1}(\vec\alpha) \in \vec{f}\RS_s(\vec\alpha) + \RS_t(\vec\alpha).
\]
By our assumption \eqref{eq:contrary+2}, the decomposition in $\AC^2\CC$ is unique. Hence,
\[
\deg P_{s-1} \leq s - 3, \qquad \deg Q_{t-1} \leq t - 3.
\]
Therefore
\[
\Cond(\AC^2, \CC) \subseteq \vec{f}\RS_{s-2}(\vec\alpha) + \RS_{t-2}(\vec\alpha),
\]
where, by convention, $\RS_0(\vec\alpha) = \{0\}$. We get
\[
\dim\Cond(\AC^2, \CC) \leq (s - 2) + (t - 2) = k - 4.
\]
This contradicts Equation~\eqref{eq:dimCond}, finishing the proof.
\end{proof}
\begin{proposition}\label{prop:t2-not-exist}
Assume that $t\ge 2$.
Then, the intersecting case cannot hold.
\end{proposition}
\begin{proof}
By Proposition \ref{prop:stronger}, we have 
$$\vec{f}\RS_{s+2}(\vec\alpha) \cap \RS_{t+2}(\vec\alpha) \neq \{0\},$$
and hence $\dim\AC^2\CC\leq k+3$.
By Proposition~\ref{prop:Randriam_CD}, this is indeed an equality. Then, we get
$$ \dim \AC^2\CC=  \dim \AC +\dim \AC\CC-1 .$$
As both $\AC=\RS_2(\vec{\alpha})$ is MDS and, from \eqref{eq:AC=Cperp}, $\AC\CC = \CC^\perp$ is MDS too, then  Theorem~\ref{thm:MZ} implies that
$\AC\CC = \RS_{k+2}(\vec\alpha)$. On one hand, from Proposition~\ref{prop:cond}, we have 
\[\Cond(\AC, \AC\CC) = {(\AC (\AC \CC)^\perp)}^{\perp} = {(\AC \CC)}^{\perp} = \CC.\]
On the other hand,
\[
\Cond(\AC, \AC\CC) = \Cond(\RS_2(\vec{\alpha}),RS_{k+2}(\vec{\alpha}))) = \RS_k(\vec{\alpha}).
\]
Thus $\CC$ would be a Reed-Solomon code, which contradicts the assumption $\dim \CC^2 = 2k$.
\end{proof}

\subsection{The intersecting case with \texorpdfstring{$t = 1$}{t = 1}}
Suppose that
\[
\CC = \vec{f}\RS_{k-1}(\vec\alpha) + \RS_1(\vec\alpha).
\]
Since
$$\vec{f}\RS_{k+2}(\vec\alpha)\cap\RS_4(\vec\alpha)\ne\{0\},$$
there exist nonzero polynomials $P_{k+1}$, $Q_3$ (following Notation~\ref{nota:deg_poly}) such that
\[
\vec{f} P_{k+1}(\vec\alpha) - Q_3(\vec\alpha) = 0.
\]
This obviously leads to the following relation
\begin{align}
\vec{f}^2P_{k+1}(\vec\alpha)-\vec{f} Q_3(\vec\alpha) {=0}. \label{eqn:Pk+1Q3C2}
\end{align}
Interestingly, assuming $k \geq 5$ the latter relation involves elements of $\CC^2$. We will call the polynomial pair $(P,Q)$ a \textit{witnessing pair}. 
This subsection aims to show that $\CC$ and any unpuncturing (see Section~\ref{ss:unpuncturing} for further details on the notion of \emph{unpuncturing}) of it are contained in a Reed--Solomon code of dimension $k+2$. We start with properties of the witnessing pair.

\begin{lemma}
The witnessing pair $(P,Q)$ can be taken coprime. 
Moreover, if the witnessing pair is coprime, then $P_{k+1}(\alpha_i)\neq 0$ for every
$i\in\operatorname{Supp}(\vec{f})$.
\end{lemma}

\begin{proof}
Assume that $P_{k+1}$ and $Q_3$ have a common root $\delta$.
{Set $\widetilde{P}_k$ and $\widetilde{Q}_2$ such that
\[
P_{k+1}(x) = (x-\delta)\widetilde{P}_k(x) \quad
\text{and}
\quad
Q_3(x) = (x-\delta)\widetilde{Q}_2(x).
\]
}
{Equation~\eqref{eqn:Pk+1Q3C2} becomes} 
$$(\vec\alpha-\delta)\left(\vec{f}^2\widetilde P_k(\vec\alpha)
-\vec{f}\widetilde Q_2(\vec\alpha)\right)=0,$$
assuming that $k \geq 4$ we deduce that
the codeword
$\vec{f}^2\widetilde P(\vec\alpha)-\vec{f}\widetilde Q(\vec\alpha)$ lies in $\CC^2$ {and}
has weight at most one, and hence is zero. Since $\CC^2$ is assumed to be MDS and hence have minimum distance $n-2k+1 = 3$.
Repeating this argument for any common root gives coprime polynomials
$P$ and $Q$ satisfying the desired equality.

For every $i\in\operatorname{Supp}(\vec{f})$, we have
$f_iP_{k+1}(\alpha_i)=Q_3(\alpha_i)$.
Thus, by coprimality, $P_{k+1}(\alpha_i)\neq 0$.
\end{proof}

\begin{lemma}
There exists a choice of $\vec\alpha$ and $\vec{f}$ for which the associated
decomposition remains intersecting with $t=1$, and the polynomial $Q$ in the coprime witnessing pair is non constant.
\end{lemma}

\begin{proof}
    Assume that $Q = \lambda \in \F$ is a constant polynomial. Equation \eqref{eqn:Pk+1Q3C2}
    becomes 
    \begin{equation}\label{eq:Q_is_constant}
    \vec{f}^2P_{k+1}(\vec\alpha)-\vec{f} \lambda=0 . 
    \end{equation}
    Note that $\deg P \geq k$ since otherwise, the above equation would yield a nontrivial relation between generators of $\AC \CC$ and contradict the hypothesis that $\dim \AC \CC = k+2$.

    We perform the change of variables 
    \begin{equation}\label{eq:change_of_variables}    
    \vec{\alpha} \leftarrow \vec{\alpha}^{-1} \quad
    \text{and} \quad \vec{f} \leftarrow \vec{f}\vec{\alpha}^{k-2}.
    \end{equation}

    Then, we have the same decomposition 
    $$ \CC = \vec{f} \RS_{k-1} (\vec\alpha) + \RS_1(\vec\alpha) .$$
    Then, we apply the change of variables \eqref{eq:change_of_variables} in the left hand side of Equation \eqref{eqn:Pk+1Q3C2} and obtain
    \begin{align*}
        \vec{f}^2 \vec\alpha^{2k-4}  P_{k+1} \left({\vec\alpha}^{-1}\right) 
        &= \vec\alpha^{2k-4} \vec{f}^2 \left( p_ 0 +p_1 {\vec\alpha}^{-1} +\cdots +  p_{k+1} {\vec\alpha}^{-k-1}\right)\\
        &=\vec\alpha^{k-5} \vec{f}^2  (p_0 \vec\alpha^{k+1} +p_1\vec\alpha^{k}+\cdots+ p_{k+1} ). 
    \end{align*}
    Plugging $ \vec\alpha= 1/ \vec\alpha' $ and $ \vec{f} = \vec{f}' \vec\alpha'^ {k-2}$ in the right side of Equation \eqref{eqn:Pk+1Q3C2}, and equating it to the right side, we get
     $$  \vec{f}^2  (p_0 \vec\alpha^{k+1} +p_1\vec\alpha^{k}+\cdots+ p_{k+1} )= \vec{f} \lambda \vec\alpha^3.  $$

    Define
    $$ \widetilde P_{k+1} \coloneqq p_0x^k+\cdots+p_{k+1} \qquad \widetilde Q_3 \coloneqq x^3.  $$
    Since $\deg P\ge k$, either $p_{k+1}$ or $p_{k}$ is non-zero. Therefore even after replacing the witnessing pair $(\widetilde P ,\widetilde Q)$ with the coprime witnessing pair 
    $$( \widetilde P/ \gcd(\widetilde P, \widetilde Q ) , \widetilde Q/ \gcd(\widetilde P, \widetilde Q ))  $$ we will have a non-constant $\widetilde Q$. 
\end{proof}
\begin{lemma}\label{lem:good_form}
    Suppose that $\CC$ is intersecting with $t=1$ and that
    $(P,Q)$ is a coprime witnessing pair with $Q$ non constant.
    Then
    $$\CC=\vec{f}\RS_{k-1}(\vec\alpha')+\RS_1(\vec\alpha')
    \subseteq P_{k+1}(\vec\alpha')^{-1}\RS_{k+2}(\vec\alpha'),$$
    where $P_{k+1}(\vec\alpha')$ has full support and
    $$\vec{f}P_{k+1}(\vec\alpha')=Q_3(\vec\alpha'),$$
    with
    $$\vec\alpha'=
    \begin{cases}
        \vec\alpha
        & \text{if } \supp(\vec{f})=[1,n],\\
        (\alpha_1,\ldots,\alpha_{n-1},\delta)
        & \text{if } \supp(\vec{f})=[1,n-1],
    \end{cases}$$
    where $\delta$ is a root of $Q$ in $\F$.
\end{lemma}
\begin{proof}
    By Lemma 8.3, we have $P(\alpha_i)\neq 0$ for every
    $i\in\supp(\vec{f})$.
    If $\supp(\vec{f})=[1,n-1]$, let $\delta$ be a root of $Q$.
    Since $P$ and $Q$ are coprime, we have $P(\delta)\neq 0$.
    Moreover, for every $i\in[1,n-1]$,
    $$Q(\alpha_i)=f_iP(\alpha_i)\neq 0,$$
    and hence $\delta\notin\{\alpha_1,\ldots,\alpha_{n-1}\}$.

    In both cases, $\vec\alpha'$ has pairwise distinct entries and
    $$\CC=\vec{f}\RS_{k-1}(\vec\alpha')+\RS_1(\vec\alpha'),$$
    since changing an evaluation point outside $\supp(\vec{f})$
    does not affect the decomposition of $\CC$.

    By construction, $P(\vec\alpha')$ has full support and
    $\vec{f}P(\vec\alpha')=Q(\vec\alpha').$
    Since $\deg Q\leq 3$ and $\deg P\leq k+1$, we have
    \begin{align*}
        P(\vec\alpha')\CC
        =Q(\vec\alpha')\RS_{k-1}(\vec\alpha')
          +\langle P(\vec\alpha')\rangle\subseteq\RS_{k+2}(\vec\alpha').
    \end{align*}
\end{proof}

Recall that our original code $\CC$ was supposed to have length $\geq 2k+3$. Then, we punctured it to a code of length $2k+2$. Thus, in the present section, we work with $\CC$ with at least one position removed. In the sequel we discuss about un-doing this puncturing process and denote by \emph{unpuncturing} of $\CC$ any code of the shape
$\punc (\CC, I)$, where $\CC$ denotes the original code and $I \supsetneq [1, 2k+2]$. Any such unpuncturing being either the original code or a puncturing should be MDS as well.

\begin{proposition}\label{prop:unp_int}
    Let $\CC\subseteq\F^{2k+2}$ be intersecting with $t=1$,
    and let $\Ct\subseteq\F^{n'}$ be an unpuncturing
    of $\CC$. Then, we have the following decomposition
    $$\Ct= \vec{f}_\text{unp} \RS_{k-1}(\at)+\RS_1(\at)
    \subseteq      v  \RS_{k+2}(\at),$$
    where $ f_{\text{unp}} \in\F^{n'}$, $f \in(\F^*)^{n'}$ 
    and $\at\in\F^{n'}$ has pairwise distinct entries.
\end{proposition}

\begin{proof}
By Lemma \ref{lem:good_form},
after changing $\vec\alpha$ and $\vec{f}$ if
necessary, we may assume that
$$\CC=\vec{f}\RS_{k-1}(\vec\alpha)+\RS_1(\vec\alpha)
\subseteq P_{k+1}(\vec\alpha)^{-1}\RS_{k+2}(\vec\alpha),$$
where $P_{k+1}(\vec\alpha)$ has full support and, 
\begin{align}\vec{f}P_{k+1}(\vec\alpha)=Q_3(\vec\alpha),\end{align}
with $P_{k+1}$ and $Q_3$ coprime and $Q_3$ non constant.  It suffices to consider an extension by one coordinate, since the general case follows by iterating the same argument.

$$G_{\Ct}=
\left(
\begin{array}{ccc|c}
1 & \cdots & 1 & a\\
f_1 & \cdots & f_n & b_0\\
f_1\alpha_1 & \cdots & f_n\alpha_n & b_1\\
\vdots & & \vdots & \vdots\\
f_1\alpha_1^{k-2} & \cdots & f_n\alpha_n^{k-2} & b_{k-2}
\end{array}
\right) =\left(\begin{array}{c|c}
     N[0] &a \\
    M[0] &b_0\\
    M[1] & b_1\\
    \vdots\\
    M[k-2]&b_{k-2}
\end{array}\right).$$

By Proposition \ref{prop:unpuncturing}, applied to the quadratic relations
$$ M[0] M [j] - M[1]M[j-1]=0 \quad \text{and} \quad (M[j])^2- M[j-1]M[j+1]=0$$
respectively, we get
\begin{align}
b_0b_j=b_1b_{j-1}\quad(2\le j\le k-2),
\qquad
b_j^2=b_{j-1}b_{j+1}\quad(1\le j\le k-3).
\label{eq:yi}
\end{align}

Since $k\ge 5$, the relation $f^2P(\vec \alpha) -f Q_3(\vec\alpha)$ can be expressed as a homogeneous quadratic form in $N[0],M[0],\ldots,M[k-2]$. Again, by Proposition \ref{prop:unpuncturing}, this relation is extended to the last coordinate. 
\begin{equation}\label{eq:second-relation}
    \sum_{r=0}^{k-2}p_rb_0b_r
    +\sum_{r=k-1}^{k+1}p_rb_{r-k+2}b_{k-2}
    -a\sum_{j=0}^3q_jb_j=0.
\end{equation}

Assume first that $b_0\neq 0$. By Equation \eqref{eq:yi},
setting $c=b_1/b_0$, we obtain
$$b_j=b_0c^j \qquad (0\leq j\leq k-2).$$
Substituting into Equation \eqref{eq:second-relation}, we get
$$b_0P_{k+1}(c)=aQ_3(c).$$
Since $P_{k+1}$ and $Q_3$ are coprime and $b_0\neq 0$,
we have $Q_3(c)\neq 0$. Hence,
\begin{align*}
    (a,b_0,\ldots,b_{k-2})
    =\frac{b_0}{Q_3(c)}
    \left(P_{k+1}(c),Q_3(c),\ldots,c^{k-2}Q_3(c)\right).
\end{align*}

Moreover, $c\notin\{\alpha_1,\ldots,\alpha_n\}$. To see this,
assume that $c=\alpha_i$, we consider the $i$--th column $(1,f_i,\ldots, f_i \alpha_i^{k-2})$. Then Equation \eqref{eq:second-relation} gives $b_0 P_{k+1}(c) =aQ_3(c)$. Together with this, we use the equation $fP_{k+1} (\alpha_i) = Q_3(\alpha_i)$. We get $ b_0 =a f_i$. That is to say, the added column is $a$ times the $i$--th column. This is not possible since $\widetilde\CC$ is MDS. 

When $a=0$, the multiplier of $\RS_1(\at)$ is $(1,\ldots,1,0) $. To change this vector to the all-ones vector, we have to normalize. 
We replace $N[0]$ by $N[0]+\lambda M[0]$,
choosing $\lambda\in\F^*$ so that the first row has full support.
We divide each column by its entry in this row. The new multiplier is
$$
\vec{f}_{\mathrm{unp}}
=
\left(
{f_1}/{(1+\lambda f_1)},
\ldots,
{f_n}/{(1+\lambda f_n)},
{1}/{\lambda}
\right).
$$
The witnessing pair becomes $(P_{k+1}+\lambda Q_3,Q_3)$,
so the argument can be iterated.

Now, we assume $b_0=0$. Equation \eqref{eq:yi} gives
$b_1=\cdots=b_{k-3}=0.$

Assume first that $b_{k-2}\neq 0$.
Choose $\gamma\in\F\setminus\{\alpha_1,\ldots,\alpha_n\}$
such that $Q(\gamma)\neq 0$, and set
$$\vec\alpha'=(\vec\alpha-\gamma)^{-1},
\qquad \vec{f}'=\vec{f}(\vec\alpha-\gamma)^{k-2}.$$
Define
$$\widetilde P(x)\coloneqq x^{k+1}P(\gamma+1/x),
\qquad \widetilde Q(x)\coloneqq x^3Q(\gamma+1/x).$$
Then
$\vec{f}'\widetilde P(\vec\alpha')=\widetilde Q(\vec\alpha').$
After cancelling their common factors, we obtain
a coprime witnessing pair. The second polynomial remains non constant, since
$\deg \widetilde{Q}=3$ and
$\gcd(\widetilde{P},\widetilde{Q})\mid x^2$.
Replacing the rows $\vec{f}\vec\alpha^j$ by $\vec{f}'(\vec\alpha')^j$,
the added column becomes
$$(a,b_{k-2},0,\ldots,0).$$
Thus, we return to the case $b_0\neq 0$, with $c=0$.

Finally, suppose that $b_0=b_{k-2}=0$.
Since $\Ct$ is MDS, we have $a\neq 0$.
Moreover, $\vec{f}$ has full support, since otherwise two columns
of $G_{\Ct}$ would be proportional.
Choose a root $\delta$ of $Q_3$.
By coprimality, $P_{k+1}(\delta)\neq 0$.
Moreover, for every $i\in[1,n]$,
$$Q_3(\alpha_i)=f_iP_{k+1}(\alpha_i)\neq 0,$$
and hence $\delta\notin\{\alpha_1,\ldots,\alpha_n\}$.
Thus, the added column can be written as
$$(a,0,\ldots,0)=
\frac{a}{P_{k+1}(\delta)}
\left(P_{k+1}(\delta),Q_3(\delta),
\ldots,\delta^{k-2}Q_3(\delta)\right).$$

\end{proof}
\begin{proposition}\label{prop:intersecting}
  Assume that $\CC\subseteq \F^n$ with $n \geq 2k+3$ an MDS code. If
  the puncturing $\CC_1$ of $\CC$ defined in Section~\ref{ss:A_B} has
  the following intersecting decomposition
    $$\CC_1 = f\RS_{s}(\vec\alpha) \oplus \RS_t (\alpha), $$
    then, we have $t=1$. Moreover, the code $\CC$ satisfies the following
    $$ \RS_{k-1}(\vec\alpha_{unp}) \subseteq \CC \subseteq   \vec{v}\RS_{k+2}(\vec\alpha_{unp})  $$
    for some $\vec{\alpha}_{unp}\in \F^n$ with distinct entries and $\vec{v}\in {(\F^{\times})}^n$.
\end{proposition}
\begin{proof}
    By Proposition \ref{prop:t2-not-exist}, if $t\ge 2$, then the intersecting case cannot hold. Then we apply Proposition \ref{prop:unp_int} to conclude. 
    \end{proof}
\begin{remark}
    The outer Reed--Solomon code in Proposition \ref{prop:intersecting} can be taken $k+1$ dimensional instead of $k+2$. This will be clarified in Section~\ref{sec:rectification}.
\end{remark}

\section{The non-intersecting case}
In this section too, we reason on the puncturing $\CC_1$ of $\CC$ of length $2k+2$ as it was defined in Section~\ref{sec:setting}. The code $\AC$ and $\BC$ refer to the codes introduced in \eqref{eq:AC-BC}. Again, to keep light notation we denote the punctured codes as $\CC$ and $\BC$ omitting the subscripts. We emphasize again that \textbf{the code $\CC$ denotes a code of length} $2k+2$.
Recall that we assume $k\ge 6$ and $\F$ is algebraically closed.

This time, we restrict to the case where the enlarged Reed--Solomon spaces intersect trivially:
\begin{equation}\label{eq:nonintersecting}
\vec{f}\RS_{s+3}(\vec\alpha) \cap \RS_{t+3}(\vec\alpha) = \{0\}
\end{equation}
equivalently, we assume from now that $\dim \AC^3 \CC = k+6$.

Recall that
by Lemma~\ref{lem:setting}, the MDS codes 
\[
\AC = \langle 1, \vec\alpha \rangle \subseteq \BC = \langle 1, \vec\alpha, \vec\beta \rangle,
\]
satisfy
\begin{align}
\dim(\AC\CC) = \dim(\AC) + \dim(\CC) = k+2 \quad\text{and}\quad \dim(\BC\CC) = \dim(\BC) + \dim(\CC) = k+3.\label{eqn:dims}
\end{align}
By Proposition~\ref{prop:decomp} together with Corollary~\ref{cor:w(f)},
\[
\CC = \vec{f}\RS_s(\vec\alpha) + \RS_t(\vec\alpha), \qquad \text{where}
\qquad s \geq t,
\quad \text{and}\quad w( \vec{f}) \geq n - t.
\]
For codes satisfying~\eqref{eq:nonintersecting}, we derive a polynomial
relation between $\vec\alpha$ and $\vec{f}$, which allows us to describe $\CC$
as an evaluation code on an algebraic curve.
Before proceeding, we recall that we keep on using Notation~\ref{nota:deg_poly} where a polynomial $P$ might be denoted $P_k$ to emphasize that its degree is at most $k$.

The ultimate goal of this section is to show that the points $(\alpha_i, f_i)$ lie on a curve of genus at most one.
The key observation for this result is the following equality
\begin{equation}\label{eq:BC}
\BC\CC = \AC\CC + \vec\beta \CC = \AC\CC + \vec\beta \vec{f}\RS_s(\vec\alpha) +\vec\beta\RS_t(\vec\alpha).
\end{equation}
By Equation~\eqref{eqn:dims}, we know that $\BC\CC/\AC\CC$ is a one-dimensional quotient. Therefore, in \eqref{eq:BC}, adding the two spaces $\vec\beta \vec{f}\RS_s(\vec\alpha)$
and $\vec\beta\RS_t(\vec\alpha)$ to $\AC\CC$ increases its dimension by exactly one.

Note that the elements $\vec\beta \vec{f}$ and $\vec\beta\vec\alpha \vec{f}$ modulo $\AC\CC$ are linearly dependent. Hence there exists an element $\vec{c} \in \AC\CC$ such that either
\begin{equation}\label{eq:c-cases}
\vec{c} = \vec\beta \vec{f} \quad\text{or}\quad \vec{c} = \lambda\vec\beta \vec{f} + \vec\beta\vec\alpha \vec{f} = \vec\beta(\lambda \vec{f} + \vec\alpha \vec{f}),
\end{equation}
for some constant $\lambda \in \F$. As $\dim \AC\CC = k + 2$, we have
\[
\AC\CC = \vec{f}\RS_{s+1}(\vec\alpha) \oplus \RS_{t+1}(\vec\alpha).
\]
Therefore, following Notation~\ref{nota:deg_poly}, the codeword $\vec{c}$ can be written as
\begin{equation}\label{eq:decomp_c}
\vec{c} = \vec{f}P_s(\vec\alpha) + Q_t(\vec\alpha),
\end{equation}
for polynomials $P_s$ and $Q_t$ and this decomposition is unique. Moreover, we have 
\begin{align} \begin{cases}
    \vec{c}\RS_s(\vec\alpha) \subseteq \BC\CC &\text{if } \vec{c}=\vec\beta \vec{f} \\
     \vec{c}\RS_{s-1}(\vec\alpha) \subseteq \BC\CC&\text{if } \vec{c}=\vec\beta(\lambda \vec{f} + \vec\alpha \vec{f}). \label{eqn:contain}
\end{cases}\end{align}
This motivates the purpose of the following subsection. We give bounds on the degrees of $P$ and $Q$ in the decomposition \eqref{eq:decomp_c} of $\vec{c}$ that are much sharper than $s$ and $t$ under conditions as in equation \eqref{eqn:contain}.

\subsection{Tools}
We begin with two technical lemmas that will be used as key tools in the arguments that follow.

\begin{lemma}\label{lem:tool1}
Assume that $\vec{f}\RS_{s+3}(\vec\alpha) \cap \RS_{t+3}(\vec\alpha) = \{0\}$. Let
\(
\vec{y} \in \vec{f}\RS_{s+2}(\vec\alpha) \oplus \RS_{t+2}(\vec\alpha) \setminus \AC\CC
\), that is to say \begin{equation}\label{eq:decomp_y}
\vec{y} = \vec{f}N_{s+1}(\vec\alpha) + M_{t+1}(\vec\alpha),
\end{equation}
where either $N$ or $M$ has full degree. 
Then,
\[
\dim (\AC \CC + \langle \vec{y}, \vec{y}\vec\alpha \rangle) = \dim(\AC\CC) + 2.
\]
\end{lemma}

\begin{proof}
Assume for contradiction that there exists $\lambda \in \F$ such that $\vec{y}\vec\alpha - \lambda \vec{y} \in \AC\CC$. Equation~\eqref{eq:decomp_y} gives,
\begin{equation}\label{eq:linear_combination_y_in_AC}
\vec{y}\vec\alpha - \lambda \vec{y} = \vec{f}\bigl(\vec\alpha N_{s+1}(\vec\alpha) - \lambda N_{s+1}(\vec\alpha)\bigr) + \bigl(\vec\alpha M_{t+1}(\vec\alpha) - \lambda M_{t+1}(\vec\alpha)\bigr) \in \AC\CC
\end{equation}
and since either $N$ or $M$ is full degree, then,
\begin{equation}\label{eq:degrees}
\text{either}\quad \deg\bigl(xN_{s+1}(x) - \lambda N_{s+1}(x)\bigr) = s + 2 \quad \text{or}\quad \deg(xM_{t+1}(x)-\lambda M_{t+1}(x)) = t+2.
\end{equation}
By Equation~\eqref{eq:nonintersecting}, the decomposition \eqref{eq:linear_combination_y_in_AC} into $\vec{f}\RS_{s+3}(\vec\alpha) \oplus \RS_{t+3}(\vec\alpha)$ is unique and $\vec{y}\vec\alpha - \lambda \vec{y}$ being in $\AC\CC$ requires the degrees of the summands to be bounded by $s$ and $t$ respectively, which contradicts Equation~\eqref{eq:degrees}. 
\end{proof}

The following technical statement is the crux of the forthcoming proof to improve the bounds on the degrees of $P,Q$ in Equation~\eqref{eq:decomp_c}. Note that we implicitly use the classical convention that the degree of the zero polynomial is $- \infty$.

\begin{lemma}\label{lem:tool2}
Assume that $\vec{f}\RS_{s+3}(\vec\alpha) \cap \RS_{t+3}(\vec\alpha) = \{0\}$. 
\begin{enumerate}
  \item\label{item:tool2.1} Let $m \geq 2$ and let $\vec{c} = \vec{f}P(\vec\alpha) + Q(\vec\alpha)$ with $\deg P \leq s$ and $\deg Q \leq t$. If
  \[
  \dim\bigl(\AC\CC + \vec{c}\RS_m(\vec\alpha)\bigr) \leq s + t + 3 = \dim \AC \CC +1,
  \]
  then, 
  \[
  \deg (P)\leq s-m+2 \qquad \text{and} \qquad
   \deg (Q) \leq t-m+2.
  \]   
  \item\label{item:tool2.2} Let $m \geq 2$ and let $\vec\alpha \vec{c} = \vec{f}P(\vec\alpha) + Q(\vec\alpha)$ with $\deg P \leq s$ and $\deg Q \leq t$. If 
  \[
  \vec{c} \notin \AC\CC \quad \text{and} \quad \dim\bigl(\AC\CC + \vec{c}\RS_m(\vec\alpha)\bigr) \leq s + t + 3  = \dim \AC \CC +1,
  \]
  then, 
  \[\deg(P)\leq s-m+2 \qquad \text{and} \qquad \deg(Q) \leq t-m+2.\]
\end{enumerate}
\end{lemma}

\begin{proof}
(\ref{item:tool2.1}) Set $r \coloneqq \min(s + 1 - \deg P,\ t + 1 - \deg Q)$. We want to prove $r \geq m - 1$. Assume for contradiction that $r \leq m - 2$. 
Consider
\[
\vec{\alpha}^r \vec{c} =  \vec{f}{\vec{\alpha}}^r P(\vec\alpha) + {\vec{\alpha}}^r Q(\vec\alpha).
\]
By definition of $r$ the following inequalities hold and one of them is attained:
\begin{align*}
\deg(x^rP(x)) &= r + \deg P \leq s + 1\\
\deg(x^rQ(x)) &= r + \deg Q \leq t + 1.
\end{align*}
Hence, we can apply Lemma~\ref{lem:tool1} to $N(x)  =  x^rP(x)$ and $M(x)=x^rQ(x)$, and deduce that
\begin{equation}\label{eq:dimAC+something}
\dim (\AC\CC + \langle\vec{\alpha}^r\vec{c}, \vec\alpha^{r+1} \vec{c} \rangle)= s + t + 4.
\end{equation}
But if $r \leq m-2$, then both $\vec{\alpha}^r \vec{c}$ and $\vec{\alpha}^{r+1}\vec{c}$ lie in $\vec{c}\RS_m(\vec{\alpha})$. Thus, Equation~\eqref{eq:dimAC+something} contradicts the assumption $\dim\bigl(\AC\CC + \vec{c}\RS_m(\vec\alpha)\bigr) \leq  \dim \AC \CC +1$. Therefore, $r \geq m - 1$, which gives the claimed bounds on degrees of $P$ and $Q$. 

\begin{figure}[h]
    \centering
\begin{tikzpicture}[scale=0.7,domain=-3:10]
\begin{scope}
\fill[lightgray,opacity=0.5] 
    (0,4.75) -- (0,5.75)-- (10.75,5.75) -- (10.75,0)-- (9.75,0) -- (9.75,4.75)-- cycle;
\end{scope}
\node at (1,6.75) {\tiny$ \deg (x^i Q(x) )$};
\node at (12.1,0.3) {\tiny$ \deg (x^i P(x))$};

\draw[color=black]  (2pt,0.5) -- (-2pt,0.5) node[left] {\footnotesize $\deg Q$};
\draw[color=black]  (2pt,4.5) -- (-2pt,4.5) node[left] {\footnotesize $t$};
\draw[color=black]  (2pt,6) -- (-2pt,6) node[left] {\footnotesize $t+3$};
\draw[color=black]  (2pt,5.5) -- (-2pt,5.5) node[left] {\footnotesize $t+2$};
\draw[color=black]  (2pt,5) -- (-2pt,5) node[left] {\footnotesize $t+1$};

\draw[color=black] (9.5,2pt) -- (9.5,-2pt)
    node[below=6pt, anchor=west, rotate=-90] {\footnotesize $s$};
\draw[color=black] (10,2pt) -- (10,-2pt)
    node[below=6pt, anchor=west, rotate=-90] {\footnotesize $s+1$};
\draw[color=black] (10.5,2pt) -- (10.5,-2pt)
    node[below=6pt, anchor=west, rotate=-90] {\footnotesize $s+2$};
\draw[color=black] (11,2pt) -- (11,-2pt)
    node[below=6pt, anchor=west, rotate=-90] {\footnotesize $s+3$};

\draw[color=black]  (1,2pt) -- (1,-2pt) node[below] {\footnotesize $\deg P$};
\draw[very thin, color=gray,opacity=0.2,step=0.5] (0,0) grid (11,6);
\draw[->,color=black] (0,0) -- (0,6.5);
\draw[->,color=black] (0,0) -- (11.5,0);

\node[circle,fill,inner sep=1pt, gray] at (1,0.5) {};
\node[circle,fill,inner sep=1pt, gray] at (6,5.5) {};
\node[circle,fill,inner sep=1pt, gray] at (5.5,5) {};
\node[circle,fill,inner sep=1pt, gray] at (5,4.5) {};
\draw[->,color=black] (1,0.5)-- (6,5.5)node[midway, above,sloped]{\footnotesize\text{multiplication by $\vec\alpha$}};

\end{tikzpicture}
    \caption{The figure illustrates Part 2. The dots on the line represent $\vec{c},\vec\alpha^{r-1 }\vec{c}, \vec\alpha^{r}\vec{c},\vec\alpha^{r+1 } \vec{c}$. There cannot be more than two dots in the gray area due to Part 1. 
    One can also see why the non-intersecting assumption is needed:
    without it, the terms $\vec{f}P(\vec\alpha)$ and $Q(\vec\alpha)$ could cancel
    each other. }
    \label{Fig}
\end{figure}

\noindent (\ref{item:tool2.2}) If $m = 2$, the asserted degree bounds follow directly from $\deg P \leq s$ and $\deg Q \leq t$. For the degree-bound argument, we may therefore assume $m \geq 3$.
Observe that
$$\dim( \AC\CC+  (\vec\alpha \vec{c})\RS_{m-1} (\vec\alpha) )\le \dim(\AC\CC+\vec{c}\RS_m(\vec\alpha)) \le s+t+3. $$
Hence, we can apply part (1) to $\vec\alpha \vec{c}$ in the place of $\vec{c}$ and $m - 1$ in the place of $m$.
It gives:
\begin{align}
\label{eq:deg_of_P} \deg P &\leq s-m +3,\\
\label{eq:deg_of_Q} \deg Q &\leq t-m +3.
\end{align}
We are done if we show that the upper bounds cannot be attained. To get a contradiction, without loss of generality, assume that Inequality \eqref{eq:deg_of_P} is attained. Then
\[
\vec\alpha^{m-1}\vec c =\vec\alpha^{m-2}(\vec\alpha \vec{c}) = \vec\alpha^{m-2}\bigl(\vec{f}P_{s-m+3}(\vec\alpha) + Q_{t-m+3}(\vec\alpha)\bigr) \in \RS_{s+2} (\vec\alpha)\oplus\RS_{t+2}(\vec\alpha) \setminus \AC\CC.
\]
Since both $\vec c,\vec\alpha^{m-1}\vec c \not \in   \AC\CC$, they have to be in the same class modulo $\AC\CC$. Thus means for some nonzero $\lambda \in \F  $, we have
\[
\vec{c} - \lambda\vec\alpha^{m-2}\bigl(\vec{f}P_{s-m+3}(\vec\alpha) + Q_{t-m+3}(\vec\alpha)\bigr) {\in \AC \CC}
\]
Hence, there exist polynomials $G_s,H_t$ such that
\[
\vec{c} = \lambda\vec\alpha^{m-2}\bigl(\vec{f}P_{s-m+3}(\vec\alpha) + Q_{t-m+3}(\vec\alpha)\bigr) + \vec{f}G_s(\vec{\alpha}) + H_t(\vec{\alpha}).
\]
Hence, after renaming the polynomials
\[
\vec{c} = \vec{f}U_{s+1}(\vec\alpha) + V_{t+1}(\vec\alpha)
\]
for some polynomials $U$ and $V$ where $P$ is full degree.  By Lemma~\ref{lem:tool1}, we have 
\[
\dim\langle \AC\CC, \vec{c}, \vec{c}\vec\alpha \rangle = \dim \AC \CC+2.
\]
Since $\vec{c}, \vec{c}\vec\alpha \in \vec{c}\RS_m(\vec\alpha)$, this contradicts the assumption $\dim (\AC\CC + \vec{c}\RS_m(\vec\alpha)) \leq \dim \AC \CC +1$.
Therefore, the Inequality~\eqref{eq:deg_of_P} can never be attained, and indeed
\[
s + 1 - \deg P \geq m - 1.
\]
The proof that Inequality~\eqref{eq:deg_of_Q} is never reached is identical. 
\end{proof}

\begin{corollary}\label{cor:forbiden-form}
Let $m \geq 2$ and let $\vec\alpha \vec{c} = \vec{f}P(\vec\alpha) + Q(\vec\alpha)$ with $\deg P \leq s$ and $\deg Q \leq t$. Assume that $\vec{c} \notin \AC\CC$ and that
  \[
  \dim\bigl(\AC\CC + \vec{c}\RS_m(\vec\alpha)\bigr) \leq s + t + 3.
  \] Then, $\vec{c}$ cannot be of the form
  \begin{equation}\label{eq:forbidden-form}
  \vec{f}N_{s+1}(\vec\alpha) + M_{t+1}(\vec\alpha).
  \end{equation}
\end{corollary}
\begin{proof}
    Suppose that $\vec{c}$ has this form. Since $\vec{c} \notin \AC\CC$, Lemma~\ref{lem:tool1} gives
\[
\dim\langle \AC\CC, \vec{c}, \vec\alpha \vec{c} \rangle = \dim(\AC\CC) + 2,
\]
contradicting $\vec\alpha \vec{c} \in \AC\CC$.
\end{proof}

\subsection{Recovering the curve equation in \texorpdfstring{$(\vec\alpha, \vec{f})$}{(alpha, f)}}
Up to a change of variables
\begin{equation}\label{eq:change-var}
\vec\alpha \leftarrow \vec\alpha + \lambda
\end{equation}
for some constant $\lambda \in \F$, Equation~\eqref{eq:BC} entails that we have either $\vec{f} \vec\beta \in \AC\CC$ or $\vec{f}\vec\alpha\vec\beta \in \AC\CC$. That is to say for some polynomials $P$ and $Q$ with $\deg P \leq s$ and $\deg Q \leq t$, we have
\begin{equation}\label{eq:fbeta}
\vec{f}P_s(\vec\alpha) + Q_t(\vec\alpha) =
\begin{cases}
\vec{f}\vec\beta & \text{if } \vec{f}\vec\beta \in \AC\CC,\\
\vec{f}\vec\alpha\vec\beta & \text{if } \vec{f}\vec\beta \notin \AC\CC.
\end{cases}
\end{equation}
\begin{lemma}\label{lem:Q-nonzero}
We have $Q \neq 0$ in Equation~\eqref{eq:fbeta}.
\end{lemma}

\begin{proof}
Assume for contradiction that $Q = 0$, then $P \neq 0$. 
We apply Lemma~\ref{lem:tool2},  to Equation~\eqref{eq:fbeta}, taking $\vec{c}=\vec{f}\vec\beta$ and $m=s$ for both cases.
If $\vec{f}\vec{\beta} \in \AC\CC$ then, from Lemma~\ref{lem:tool2}(\ref{item:tool2.1}), we deduce that $\deg (P) \leq 2$. Similarly, if $\vec{f}\vec{\beta}\notin \AC \CC$, then from Lemma~\ref{lem:tool2}(\ref{item:tool2.2}), we also deduce that $\deg (P) \leq 2$.

Now, \eqref{eq:fbeta} gives
\begin{align}
    \vec{f}P_2(\vec\alpha) = \vec{f}L_1(\vec\alpha)\vec\beta, \quad \text{where}\quad   L_1(\vec\alpha)=\begin{cases}
        1 &\text{if }   \vec{f}\vec\beta \in \AC\CC,\\
        \alpha&\text{if }\vec{f}\vec\beta \notin \AC\CC.
    \end{cases}  \label{eq:fL_1beta}
\end{align}

First, assume that $t \geq 2$. In this case, we have $P_{2}(\vec\alpha)\in \BC\CC$, and hence
\[
\vec{v} \coloneqq L_1(\vec\alpha)\vec\beta - P_2(\vec\alpha) \in \BC\CC.
\]
The vector $\vec{v}$ vanishes on $\Supp (\vec f)$. Hence, 
\[
w(\vec{v}) \leqslant n - w(\vec{f}) \leqslant t.
\]
The code $\BC\CC$ is MDS by Lemma~\ref{lem:setting}.
Using $s+t=k\ge 4$ and $t\le s$, we get
$$d_{\min} (\BC\CC ) =2k+2-(k+3)=k-1> t .$$
Therefore, we deduce that $\vec{v} = 0$, that is $L_1(\vec\alpha)\vec\beta =P_2(\vec\alpha)$. Hence, we get
\[
L_1(\vec\alpha)\BC = \langle L_1(\vec\alpha), \vec\alpha L_1(\vec\alpha), P_2(\vec\alpha) \rangle.
\]
Since $L_1(\vec\alpha)$ has at most one zero coordinate and $\BC$ is MDS, multiplication by $L_1(\vec\alpha)$ is injective on $\BC$. As $\dim \BC = 3$, we have
\[
L_1(\vec\alpha)\BC = v \RS_3(\vec\alpha)
\]
for some $v$ with $w(v)\ge n-1$. 
Now consider the space $L_1(\vec\alpha)\BC\CC$:
\[
\dim(L_1(\vec\alpha)\BC\CC) = \dim\bigl(\vec{f}\RS_{s+2}(\vec\alpha) + \RS_{t+2}(\vec\alpha)\bigr) = k + 4.
\]
This is a contradiction since $\dim \BC \CC = k+3$.

Assume now that $t = 1$, then $s=k-1$. 
In this case, we have
\begin{align}
\AC\CC &= \vec{f}\RS_{k}(\vec\alpha) \oplus \RS_{2}(\vec\alpha).\nonumber\\
\BC\CC &= \vec{f}\RS_{k}(\vec\alpha) \oplus \RS_{2}(\vec\alpha) + \langle \vec{v} \rangle\label{eq:v}
\end{align}
for some $\vec{v}\in \BC\CC$. We will show that we can take
\begin{align}
\vec{v} =
\begin{cases}
\vec{f}\vec\alpha^{k} & \text{if } \vec{f}\vec\beta \in \AC\CC,\\
\vec{f}\vec\beta &  \text{if } \vec{f}\vec\beta \not\in \AC\CC.
\end{cases}\label{eqn:v}
\end{align}
The second case is clear. 
Assume that $\vec{f}\vec\beta\in\AC\CC$. We will show that $\vec f\vec \alpha^{k}\in \BC\CC \setminus \AC\CC$.
First, we will prove that
$\deg P_2 = 2$. 
Assume otherwise, that is $P$ has degree at most 1. Using Equation~\eqref{eq:fL_1beta} for $L_1(\vec\alpha)=1$, we get
$$ \vec{v}'\coloneqq \vec{f}(\vec\beta-P_1(\vec\alpha))=0 .$$
Note that both $\vec{\beta}$ and $P_1(\vec{\alpha}) \in  \BC$
and we know that $w( \vec{f})\ge n-t= n-1$. Hence, we observe that
$w(\vec\beta - P_1(\vec\alpha) )\le  1$. 
The MDS property of $\BC$ gives $\vec\beta = P_1(\vec\alpha)$, contradicting $\dim \BC = 3$.
Hence, we deduce that $\deg P=2$.
In summary, as $\vec f\vec \beta \in \AC\CC$, we have $L_1(\vec\alpha)=1$ and hence
\begin{equation}\label{eq:Beta=fP2}
\vec{f}P_2(\vec\alpha) = \vec{f}L_1(\vec\alpha)\vec\beta = \vec{f}\vec\beta. 
\end{equation}
Then, from \eqref{eq:BC} we know that $\vec{f}\vec{\beta}\RS_{k-1}(\vec{\alpha}) \subset \BC \CC$ and we consider
$$\vec{f}\vec\beta \RS_{k-1}(\vec\alpha)= \vec{f}P_{2}(\vec\alpha)\RS_{k-1}(\vec\alpha) \subseteq \BC\CC. $$
From \eqref{eq:v}, we also have $\vec{f} \RS_{k}(\vec\alpha)  \subseteq \BC\CC$, hence
the codeword $\vec{f}\vec\alpha^{k}\in \BC\CC\setminus \AC\CC$.

As $\vec\beta \in \BC\CC$, from \eqref{eq:v} we have
\[
\vec\beta = \lambda \vec{v} + \vec{f}S_{k-1}(\vec\alpha) + T_1(\vec\alpha).
\]
Multiply everything by $L_1(\vec\alpha)$
\[
L_1(\vec\alpha)\vec\beta = \lambda L_1(\vec\alpha)\vec{v} + \vec{f}L_1(\vec\alpha)S_{k-1}(\vec\alpha) + L_1(\vec\alpha)T_1(\vec\alpha).
\]
Restricted to the support of $\vec{f}$, we have $\vec\beta L_1(\vec\alpha)=P_2(\vec\alpha)$ by Equation \eqref{eq:fL_1beta}. Hence,
\begin{equation}\label{eq:P2-on-supp}
P_2(\vec\alpha) = \lambda L_1(\vec\alpha)\vec{v} + \vec{f}L_1(\vec\alpha)S_{k-1}(\vec\alpha) + L_1(\vec\alpha)T_1(\vec\alpha) \quad\text{on } \Supp({\vec{f}}).
\end{equation}
Since $t = 1$, we have $w( \vec{f}) \geq n - 1$, that is there is at most one coordinate outside $\Supp \vec{f}$. Say it is the last one if it exists. Define
\[
H(x) =
\begin{cases}
(x - \alpha_n) & \text{if } f_n = 0,\\
1 & \text{otherwise.}
\end{cases}
\]
From Equation~\eqref{eq:P2-on-supp}, we deduce that
\begin{align}
H(\vec\alpha)P_2(\vec\alpha) = \lambda L_1(\vec\alpha)H(\vec\alpha)\vec{v} + \vec{f}H(\vec\alpha)L_1(\vec\alpha)S_{k-1}(\vec\alpha) + L_1(\vec\alpha)H(\vec\alpha)T_1(\vec\alpha).\label{eqn:long}
\end{align}

Using Equation \eqref{eq:fL_1beta} and \eqref{eqn:v}, we write
$$
\vec vL_1(\vec\alpha)=
\begin{cases}
    \vec{f}\vec\alpha^{k}
    & \text{if } \vec{f}\vec\beta \in \AC\CC,\\
    \vec{f}\vec\beta\vec\alpha
    & \text{if } \vec{f}\vec\beta \not\in \AC\CC.
\end{cases}
$$
Plugging this in Equation \eqref{eqn:long}, we get
\[
H(\vec\alpha)P_2(\vec\alpha)
- L_1(\vec\alpha)H(\vec\alpha)T_1(\vec\alpha)
=
\begin{cases}
    \vec f \lambda H(\vec\alpha)\vec\alpha^k
    + \vec{f}H(\vec\alpha)L_1(\vec\alpha)S_{k-1}(\vec\alpha)
    & \text{if } \vec{f}\vec\beta \in \AC\CC,\\
    \lambda H(\vec\alpha)\vec{f}P_2(\vec\alpha)
    + \vec{f}H(\vec\alpha)L_1(\vec\alpha)S_{k-1}(\vec\alpha)
    & \text{if } \vec{f}\vec\beta \not\in \AC\CC.
\end{cases}
\]
Therefore,
\begin{equation}\label{eq:contradict_intersection}
H(\vec\alpha)
\bigl(P_2(\vec\alpha)-L_1(\vec\alpha)T_1(\vec\alpha)\bigr)
\in
\vec{f}\RS_{k+2}(\vec\alpha)\cap\RS_{4}(\vec\alpha).
\end{equation}

This element is nonzero. Indeed, if
$P_2(\vec\alpha)-L_1(\vec\alpha)T_1(\vec\alpha)=0$,
then, from \eqref{eq:Beta=fP2}, we would have that the word $\vec\beta-T_1(\vec\alpha)$ vanishes everywhere but possibly at entries where either $\vec{f}$
or $L_1(\vec\alpha)$ vanish. Thus, $w(\vec{\beta} - T_1(\vec{\alpha})) \leq 2$ and the MDS property of $\BC$
gives $\vec\beta=T_1(\vec\alpha)$, contradicting $\dim\BC=3$.
Thus, $P_2-L_1T_1$ is a nonzero polynomial. Therefore, $H(P_2-L_1T_1)$ is a nonzero polynomial of degree
at most $3<n$ and its evaluation
$H(\vec\alpha)(P_2(\vec\alpha)-L_1(\vec\alpha)T_1(\vec\alpha))$
is nonzero. Thus, \eqref{eq:contradict_intersection} contradicts the non-intersecting assumption.
\end{proof}

\begin{corollary}\label{cor:mu}
$s - t \in \{0, 1, 2\}$.
\end{corollary}

\begin{proof}
Note that we have $P$ and $Q$ with $\deg P \leq s$ and $\deg Q \leq t$ with
\[
\vec{f}P(\vec\alpha) + Q(\vec\alpha) =
\begin{cases}
\vec{f}\vec\beta & \text{if } \vec{f}\vec\beta \in \AC\CC,\\
\vec\alpha \vec{f}\vec\beta & \text{if } \vec{f}\vec\beta \notin \AC\CC.
\end{cases}
\]
By Lemma~\ref{lem:Q-nonzero}, we have $Q \neq 0$. Then by applying Lemma~\ref{lem:tool2}~(1) for the first case and Lemma~\ref{lem:tool2}~(2) for the second case, with $m = s$, we have the desired result:
\[
(t + 1) - \deg Q \geq s - 1, \quad\text{in particular } t + 2 \geq s. \qedhere
\]
\end{proof}

\begin{theorem}\label{thm:curve-eq}
Assume that $k\geq 5$.
Set $\mu \coloneqq s - t \in \{0, 1, 2\}$. Then there exist polynomials $A, B, C$ such that
\[
\vec{f}^2A_{\mu+2}(\vec\alpha) + \vec{f}B_2(\vec\alpha) + C_{2-\mu}(\vec\alpha) = 0,
\]
where, following Notation~\ref{nota:deg_poly}, the sub-indices denote upper bounds on the degrees.
\end{theorem}

\begin{proof}
\emph{Case 1: If $\vec{f}\vec\beta, \vec\beta \in \AC\CC$.} Using Lemma~\ref{lem:tool2}~(1) first for $\vec{c} = \vec{f}\vec\beta \in \AC\CC$ and $m = s$, and second for $\vec{c} = \vec\beta$ and $m = t$, we get
\begin{align*}
\vec{f}\vec\beta &= \vec{f}P_2(\vec\alpha) + Q_{2-\mu}(\vec\alpha),\\
\vec\beta &= \vec{f}N_{\mu+2}(\vec\alpha) + M_2(\vec\alpha).
\end{align*}
Multiplying the second one by $\vec{f}$ and equating the two equations, we get:
\[
\vec{f}P_2(\vec\alpha) + Q_{2-\mu}(\vec\alpha) - \vec{f}^2N_{\mu+2}(\vec\alpha) - \vec{f}M_2(\vec\alpha) = 0.
\]

 \emph{Case 2: $\vec{f}\vec\beta \in \AC\CC$, $\vec\beta \notin \AC\CC$.} As $k\ge 5$ and $s-t\le 2$, we have $t\ge 2$.Since $t \geq 2$
and $\dim(\BC\CC/\AC\CC) = 1$, up to a change of variables $\vec\alpha \leftarrow \vec\alpha + \lambda$, we may assume that $\vec\alpha\vec\beta \in \AC\CC$. Using Lemma~\ref{lem:tool2}~(1) for $\vec{c} = \vec{f}\vec\beta \in \AC\CC$ and $m = s$,
\[
\vec{f}\vec\beta = \vec{f}P_2(\vec\alpha) + Q_{2-\mu}(\vec\alpha).
\]

We will first prove that none of $P$ and $Q$ is full degree. To get a contradiction, assume that this is not the case. Define the element
\[
\vec{v} \coloneqq \vec{f}\vec\beta\vec\alpha^{s-1} = \vec{f}\vec\alpha^{s-1}P_2(\vec\alpha) + \vec\alpha^{s-1}Q_{2-\mu}(\vec\alpha) \in \vec{f}\vec\beta\RS_s(\vec\alpha) \subseteq \BC\CC.
\]
Since at least one of $P$ and $Q$ is full degree, we have that $\vec{v} \notin \AC\CC$. That implies
\[
\BC\CC = \AC\CC + \langle \vec{v} \rangle.
\]
Hence, we have $\vec\beta - \eta \vec{v} \in \AC\CC$ for some $\eta \in \F \setminus \{0\}$. Using the definition of $\vec{v}$ and $\AC\CC$, there exist polynomials $Y, Z$ such that
\[
\vec\beta = \eta \vec{v} + (\vec{f}Y_s + Z_t) = \vec{f}\bigl(\eta\vec\alpha^{s-1}P_2(\vec\alpha) + Y_s(\vec\alpha)\bigr) + \bigl(\eta\vec\alpha^{s-1}Q_{2-\mu}(\vec\alpha) + Z_t(\vec\alpha)\bigr).
\]
By assumption, in the above expression, either the left-hand term
has degree $s+1$ or the right-hand one has degree $t+1$.
This contradicts Corollary~\ref{cor:forbiden-form} (taking $\vec{c} = \vec{\beta}$ and $m=t$). Note that in the case $\mu = 2$, if $Q$ is not full-degree, then it must be the zero polynomial, which is impossible by Lemma~\ref{lem:Q-nonzero}. Hence, we have $\mu \neq 2$. Thus, we improved the bounds in the decomposition of $\vec{f}\vec\beta$:
\begin{equation}\label{eq:fbeta-improved}
\vec{f}\vec\beta = \vec{f}P_1(\vec\alpha) + Q_{1-\mu}(\vec\alpha).
\end{equation}
Now, we apply Lemma~\ref{lem:tool2}~(2) to $\vec{c} = \vec\beta$ and $m = t$:
\begin{equation}\label{eq:betaalpha}
\vec\beta\vec\alpha = \vec{f}N_{\mu+2}(\vec\alpha) + M_2(\vec\alpha).
\end{equation}
Using equation~\eqref{eq:fbeta-improved} and equation~\eqref{eq:betaalpha} together we get:
\[
\vec{f}\vec\alpha P_1(\vec\alpha) + \vec\alpha Q_{1-\mu}(\vec\alpha) - \vec{f}^2N_{\mu+2}(\vec\alpha) - \vec{f}M_2(\vec\alpha) = 0.
\]

\emph{Case 3: $\vec{f}\vec\beta \notin \AC\CC$.} That means after a change of variables $\vec{\alpha} \leftarrow \vec{\alpha} + \lambda$, and by using Lemma~\ref{lem:tool2}~(2), we get
\begin{equation}\label{eq:falphabeta}
\vec{f}\vec\alpha\vec\beta = \vec{f}P_2(\vec\alpha) + Q_{2-\mu}(\vec\alpha).
\end{equation}
In this case, we have
\[
\BC\CC = \AC\CC + \langle \vec{f}\vec\beta \rangle.
\]
As $\vec\beta \in \BC\CC$, there exist polynomials $N, M$ and $\lambda \in \F$ such that
\begin{equation}
    \vec\beta = \vec{f}N_s(\vec\alpha) + M_t(\vec\alpha) + \lambda \vec{f}\vec\beta \label{eq:beta}
\end{equation}
We are going to prove that
\begin{equation}\label{eq:degNM}
\deg N \leq \mu + 1 \quad\text{and}\quad \deg M \leq 1
\end{equation}
Assume for a contradiction that the claim does not hold. That means, we have
\[
r \coloneqq \min\{s + 1 - \deg N,\ t + 1 - \deg M\} \leq t - 1.
\]
Note that we assume $\deg N \leq s$ and $\deg M \leq t$ and hence $r\geq 1$.
Multiplying the equation \eqref{eq:beta} by $\vec\alpha^r$ and plugging the equation \eqref{eq:falphabeta}, we obtain
\begin{equation}\label{eq:alphar-beta}
\vec\alpha^r\vec\beta = \vec{f}\bigl(\vec\alpha^rN(\vec\alpha) + \lambda\vec\alpha^{r-1}P_2(\vec\alpha)\bigr) + \bigl(\vec\alpha^rM(\vec\alpha) + \lambda\vec\alpha^{r-1}Q_{2-\mu}(\vec\alpha)\bigr) \in \BC\CC.
\end{equation}
We will show that this element is not in $\AC\CC$. We do that by showing either the first component is of degree $s + 1$ or the second one is of degree $t + 1$.

We start by bounding the degrees of the second summand in each component of Equation~\eqref{eq:alphar-beta}:
\begin{align}
\deg(x^{r-1}P_2(x)) &= r - 1 + \deg P \leq t - 2 + 2 \leq s \label{eq:deg1}\\
\deg(x^{r-1}Q(x)) &\leq (t - 2) + (2 - \mu) \leq t. \label{eq:deg2}
\end{align}
By the definition of $r$, 
\begin{equation}\label{eq:deg3}
\text{either}\quad r + \deg N = s + 1 \quad\text{or}\quad r + \deg M = t + 1.\end{equation}
Equations~\eqref{eq:deg1}, \eqref{eq:deg2}, and~\eqref{eq:deg3} imply that
\[
\vec\alpha^r\vec\beta \in \bigl(\vec{f}\RS_{s+2}(\vec\alpha) + \RS_{t+2}(\vec\alpha)\bigr) \setminus \AC\CC
\]
as desired. That means
\[
\BC\CC = \AC\CC + \langle \vec\alpha^r\vec\beta \rangle.
\]
However, as $\vec{f}\vec\beta \in \BC\CC \setminus \AC\CC$, we have
\[
\vec{f}\vec\beta - \eta(\vec\alpha^r\vec\beta) \in \AC\CC
\]
for some $\eta \neq 0$. Rewriting~\eqref{eq:alphar-beta}, we get
\[
\vec{f}\vec\beta = \vec{f}Y_{s+1}(\vec\alpha) + Z_{t+1}(\vec\alpha)
\]
for some polynomials $X$ and $Y$ where one of them is full-degree. This contradicts Lemma~\ref{lem:tool2}(2), applied with
$\vec{c}=\vec{f}\vec\beta$ and $m=s$, as the forms is ruled out by Equation
\eqref{eq:forbidden-form}.
This finally proves equation~\eqref{eq:degNM}.
We deduce that 
\[
\vec\beta = \vec{f}N_{\mu+1}(\vec\alpha) + M_1(\vec\alpha) + \lambda \vec{f}\vec\beta.
\]
Multiplying the equation by $\vec{f}\vec\alpha$, we get
\[
\vec{f}\vec\alpha\vec\beta = \vec{f}^2\vec\alpha N_{\mu+1}(\vec\alpha) + \vec{f}\vec\alpha M_1(\vec\alpha) + \lambda \vec{f}^2\vec\alpha\vec\beta.
\]
Now we make use of equation~\eqref{eq:falphabeta} again:
\[
\vec{f}\vec\alpha\vec\beta = \vec{f}^2\vec\alpha N_{\mu+1}(\vec\alpha) + \vec{f}\vec\alpha M_1(\vec\alpha) + \lambda \vec{f}\bigl(\vec{f}P_2(\vec\alpha) + Q_{2-\mu}\bigr).
\]
Renaming the polynomials, we get
\[
\vec{f}\vec\alpha\vec\beta = \vec{f}^2N_{\mu+2}(\vec\alpha) + \vec{f}M_2(\vec\alpha).
\]
We use equation~\eqref{eq:falphabeta} one more time to get
\[
\vec{f}P_2(\vec\alpha) + Q_{2-\mu}(\vec\alpha) - \vec{f}^2N_{\mu+2}(\vec\alpha) - \vec{f}M_2(\vec\alpha) = 0. \qedhere
\]
\end{proof}

We finish this section by a lemma on $\deg C$ which will turn out to be useful.

\begin{lemma}\label{lem:C-nonzero}
In Theorem \ref{thm:curve-eq}, the term $C$ is nonzero.
\end{lemma}

\begin{proof}
There are three cases in the proof of the theorem. 
     In Case~1, we have
\[
C_{2-\mu}(\vec\alpha) = -Q_{2-\mu}(\vec\alpha),
\]
which is nonzero by Lemma~\ref{lem:Q-nonzero}. In Case~2, after the improved bound, we have
\[
\vec{f}\vec\beta = \vec{f}P_1(\vec\alpha) + Q_{1-\mu}(\vec\alpha)
\]
with $Q_{1-\mu} \neq 0$, and the constant term is
\[
C_{2-\mu}(\vec\alpha) = -\vec\alpha Q_{1-\mu}(\vec\alpha).
\]
This is nonzero as a polynomial. In Case~3, the constant term is again
\[
C_{2-\mu}(\vec\alpha) = -Q_{2-\mu}(\vec\alpha),
\]
which is nonzero by Lemma~\ref{lem:Q-nonzero}. Hence in all cases one may take $C_{2-\mu} \neq 0$.
\end{proof}
\subsection{Recovering the genus and irreducible components}

\begin{lemma}\label{lem:genus}
Let $\mu \in \{0, 1, 2\}$, and let $\F$ be a field with $\operatorname{char}(\F) \neq 2$. Let $A_{\mu+2}, B_2, C_{2-\mu} \in k[x]$ be polynomials with $A_{\mu+2} \neq 0$. Consider the affine curve
\[
E : y^2A_{\mu+2}(x) + yB_2(x) + C_{2-\mu}(x) = 0.
\]
Assume that $E$ is irreducible. Then the function field $\F(E)$ has genus $0$ or $1$.
\end{lemma}

\begin{proof}
Completing the square gives
\[
\bigl(2A_{\mu+2}(x)y + B_2(x)\bigr)^2 = \Delta(x), \qquad \Delta(x) \coloneqq B_2(x)^2 - 4A_{\mu+2}(x)C_{2-\mu}(x).
\]
Setting
\[
z \coloneqq 2A_{\mu+2}(x)y + B_2(x),
\]
the curve is birational to $z^2 = \Delta(x)$. By the degree constraints,
\[
\deg\Delta \leq \max\{2\deg B_2,\ \deg A_{\mu+2} + \deg C_{2-\mu}\} \leq 4.
\]
If $\Delta$ is square-free, then by \cite[Proposition 6.2.3(b)]{Sti09}, the genus is $0$ or $1$.

If $\Delta$ is not square-free, write
\[
\Delta(x) = u(x)^2\Delta'(x),
\]
where $\Delta'(x)$ is square-free. Setting
\[
z' = \frac{z}{u(x)},
\]
we obtain the birational model
\[
z'^2 = \Delta'(x).
\]
Since $\deg\Delta' \leq \deg\Delta \leq 4$, again by \cite[Proposition 6.2.3(b)]{Sti09}, the genus is $0$ or $1$.
\end{proof}

\begin{theorem}\label{thm:irreducible}
Assume that $k \geq 6$.
Let $\CC \subseteq \F^{2k+2}$ be an MDS code of dimension $k$. Assume that $\CC^2$ and $\AC\CC$ are also MDS and $\dim(\CC^2) = 2k$. Suppose that
\[
\CC = \vec{f}\RS_s(\vec\alpha) + \RS_t(\vec\alpha),
\]
where $s, t \geqslant 1$, $s + t = k$, and $\vec\alpha \in \F^{2k+2}$ has pairwise distinct entries. Suppose that
\[
\vec{f}^2A_{\mu+2}(\vec\alpha) + \vec{f}B_2(\vec\alpha) + C_{2-\mu}(\vec\alpha) = 0,
\]
where $\mu = s - t \in \{0, 1, 2\}$, the subscripts denote upper bounds on the degrees, and $C_{2-\mu} \neq 0$. Set
\[
F(x, y) \coloneqq y^2A_{\mu+2}(x) + yB_2(x) + C_{2-\mu}(x).
\]
If $F$ is reducible, then the points
\[
(\alpha_i, f_i), \qquad i = 1, \dots, 2k + 2,
\]
all lie on the same irreducible component of the curve $F(x, y) = 0$.
\end{theorem}
\begin{proof}
First, suppose that
$$F(x,y) =U(x) G(x,y)$$
for some univariate polynomial $U$ and some polynomial $G$ such that $\deg_x G \le \mu+2$ and $\deg_y G \le 2$.
Hence, we get
$G(\vec\alpha,\vec{f}) \in \CC^2 $ and 
$$ U(\vec\alpha) G(\vec\alpha,\vec{f}) =0. $$
Observe that as  $\deg_x U \le \deg C_{2-\mu} \le 2 ,$ and  $\alpha_i$'s are distinct
$$\supp (G(\alpha_i,f_i)  )\le \deg_x U\le  2.$$
Since $\CC^2$ is MDS, we have $d_{min} (\CC^2) =3$, forcing $ G(\alpha_i,f_i)  =0$ for all $i$. 

If $G$ is irreducible then we are done. Otherwise, we have the following decomposition 
    \[
G(x,y)
=
\bigl(M(x)y+N(x)\bigr)\bigl(D(x)y+E(x)\bigr).
\]
We want to show that either
$$M(\vec\alpha)\vec{f}+N(\vec\alpha) =0\quad\text{or}\quad D(\vec\alpha)\vec{f}+E(\vec\alpha)=0.$$

Assume for a contradiction that this is not the case. 
Comparing the coefficients of $y^2$ and the constant terms, we have
\begin{align}
UMD=A_{\mu+2},\qquad UNE=C_{2-\mu}.\label{eq:une}
\end{align}
Hence
$$
\deg M,\deg D\leq\mu+2,\qquad
\deg N,\deg E\leq2-\mu.
$$ 
Suppose first that $k\geq 7$.
Then, we have
\begin{align}
    s-1 \ge \mu+2 \qquad \text{and} \qquad t-1\ge 2-\mu\label{eq:k_eq}
\end{align}
Indeed, assuming $k = s+t \geq 7$ and since $\mu = s-t \leq 2$, we get $ t\ge 3$, and $t\ge 3$ which entails both the above inequalities. 

Then $ M(\vec\alpha ),D(\vec\alpha)\in \RS_{s}(\vec\alpha)$ and $N(\vec\alpha), E(\vec\alpha)\in \RS_t(\vec\alpha)$, and hence we get
$$
M(\vec\alpha)\vec{f}+N(\vec\alpha)\text{ and }
D(\vec\alpha)\vec{f}+E(\vec\alpha)\in\CC.$$
Using the fact that $\CC$ is MDS, we obtain
$$w(\bigl(M(\vec\alpha)\vec{f}+N(\vec\alpha)\bigr)) \ge 2k+2-k+1=k+3.$$
Similarly,
$$w(\bigl(D(\vec\alpha)\vec{f}+E(\vec\alpha)\bigr)) \ge 2k+2-k+1=k+3.$$
Hence, the sum of weights $\ge 2k+6$. Since $G(\vec\alpha,\vec{f} ) =0$, 
$$  \supp(\bigl(D(\vec\alpha)\vec{f}+E(\vec\alpha)\bigr)) \cap \supp(\bigl(M(\vec\alpha)\vec{f}+N(\vec\alpha)\bigr))=\emptyset. $$
But $2k+6\ge n=2k+2$
Hence $G(x,y)$ cannot vanish at $(\vec\alpha,\vec{f}) $.

It remains to consider $k=6$. The case $\mu =0$ and $s=t=3$ already passes the condition in equation \eqref{eq:k_eq}. But the case $\mu=2$, $s=4$ and $t=2$, does not pass the condition.
In this case $N,E$ are constant and $\deg M+\deg D\le4$ by equation \eqref{eq:une}.
Without loss of generality, assume $\deg M\le2$.
Then
$$M(\vec\alpha)\vec{f}+N(\vec\alpha)\in \CC,
\qquad D(\vec\alpha)\vec{f}+E(\vec\alpha)\in \AC\CC.$$
Since $\CC$ and $\AC\CC$ are MDS of dimensions $k$ and $k+2$,
respectively, the two nonzero factors have supports of total size
at least
$$(n-k+1)+(n-k-1)=2n-2k>n.$$
This contradicts their supports being disjoint.
\end{proof}
\subsection{Unpuncturing}

\begin{proposition}\label{prop:unpucture}
Let $n\ge2k+2$, $s+t=k\ge6$, and $\mu=s-t\in\{0,1,2\}$.
Let $\CC\subseteq\F^n$ be an elliptic evaluation code obtained
by evaluating
$$\langle1,x,\ldots,x^{t-1},y,yx,\ldots,yx^{s-1}\rangle$$
on the irreducible curve
$$F(x,y)=y^2A_{\mu+2}(x)+yB_2(x)+C_{2-\mu}(x)=0,$$
where the subscripts denote upper bounds on the degrees.

Let $\Ct\subseteq\F^{n+1}$ be an MDS unpuncturing of $\CC$
such that $\Ct^2$ is MDS and $\dim(\Ct^2)=2k$.
Then $\Ct$ is Schur equivalent to an elliptic evaluation code. 
\end{proposition}
\begin{proof}
Consider the generator matrix
    $$G_{\Ct}=\begin{pmatrix}\vec{N}[0] \\ \vdots \\\vec{N}[t-1] \\\vec{M}[0] \\ \vdots \\ \vec{M} [s-1]\end{pmatrix}=
    \left(\begin{array}{ccc|c}
        1 & \cdots & 1 &a_0 \\
        \vdots & & \vdots\\
        \alpha_1^{t-1} & \cdots & \alpha_{2k+2}^{t-1} &a_{t-1}\\
        f_1 & \cdots & f_{2k+2}&b_0 \\
        \vdots & & \vdots\\
        f_1\alpha_1^{s-1} & \cdots & f_{2k+2}\alpha_{2k+2}^{s-1} &b_{s-1}
    \end{array}\right).$$
    with $s+t=k$ and $s-t\in\{0,1,2\}$.
The original generator matrix is obtained by evaluating the functions
\begin{align}1,x,\ldots,x^{t-1},y,yx,\ldots,yx^{s-1}.\label{eq:functions}\end{align}
We show that the added column is a nonzero scalar multiple
of their evaluation vector at another point on the curve.

We make use of the fact that $\Ct^2$ is also an MDS code.
In particular $\CC^2$ and $\Ct^2$ have the same dimension.
Moreover, each of
$$F(x,y),\ xF(x,y),\ldots,x^{k-4}F(x,y)$$
is a linear combination of products of the functions in equation \eqref{eq:functions} when $k\ge 4$.  Thus, from Proposition~\ref{prop:unpuncturing}, the corresponding quadratic relations also hold in the added coordinate.

By comparing the products of suitable rows that agrees on the coordinates $[1,n]$, we deduce the following: 
\begin{equation}\label{eqn: N.M}
\begin{aligned}
a_i a_{j+1}&=a_{i+1}a_j
&&(0\le i,j<t-1),\\
b_i b_{j+1}&=b_{i+1}b_j
&&(0\le i,j<s-1),\\
a_i b_{j+1}&=a_{i+1}b_j
&&(0\le i<t-1,\ 0\le j<s-1).
\end{aligned}
\end{equation}
Equation \eqref{eqn: N.M} shows that all pairs
$(a_i,a_{i+1})$ and $(b_j,b_{j+1})$ are scalar multiples
of a common nonzero pair.
Consequently, there exist $u,v,c,d\in\F$, with
$(u,v)\ne(0,0)$ and $(c,d)\ne(0,0)$, such that
$$a_i=c\,u^iv^{t-1-i}\quad(0\le i<t),
\qquad
b_j=d\,u^jv^{s-1-j}\quad(0\le j<s).$$
Substituting these expressions into the relations $x^rF=0$, for $0\le r\le k-4$, shows that the added column is, up to scaling, the evaluation of the functions in \eqref{eq:functions} at a point on the elliptic curve. By the MDS property of $\Ct$, this point must be distinct from the original evaluation points. Thus $\Ct$ is Schur equivalent to an elliptic evaluation code.
\end{proof}

\section{A rectification principle and proof of Theorem A when $\F$
  is algebraically closed}\label{sec:rectification}

Toward a proof of Theorem A, we may use a former inverse theorem that did not hold for codes but for subspaces of function fields. Codes can be deduced from such subspaces by evaluation at a given pair of places. The following statement can be useful to ``lift'' some code questions to the function field setting and then apply inverse theorems for function fields. Note that a similar approach also called \emph{rectification} was already used in additive combinatorics for instance to deduce some properties of sumsets in $\mathbb{Z}/n \mathbb{Z}$ from inverse
theorems in $\mathbb Z$. See for instance \cite{BLR98}.

The idea of the rectification principle is the following one.
If $\CC$ arises as an evaluation code from a space $S$ contained in a function field,
then $\CC^2$ arises as the evaluation of $S^2$.
Now if the evaluation map is injective on
$S^2$, then $\CC$ will inherit from structural properties of $S$. This will be clarified in
the following proof which proves Theorem A under the assumption that $\F$ is algebraically closed.

\begin{proof}[Proof of Theorem A when $\F$ is algebraically closed]
  From Proposition~\ref{prop:decomp} together with Corollary~\ref{cor:w(f)}, the puncturing of $\CC$ on a subset $I \subset [1,n]$ with $|I| = 2k+2$, decomposes as
  $$\punc(\CC, I)= \vec{f}\RS_s(\vec\alpha)\oplus\RS_t(\vec\alpha)$$
  for some $\vec{\alpha}$ with distinct entries, some integers $s\geq t$ such that $s+t=k$ and some $\vec{f}$ with $w(\vec{f}) \geq 2k+2-t$.
    Suppose first that 
    $$\vec{f}\RS_{s+3}(\vec\alpha)\cap \RS_{t+3}(\vec\alpha) \ne\{0\}.$$
    By Proposition \ref{prop:t2-not-exist}, $t=1$. Next, from
    Proposition~\ref{prop:intersecting}, the (punctured) code $\CC$
    satisfies $\CC \subset \vec{v} \RS_{k+2}(\vec\alpha)$ for some
    $\vec{v} \in {(\F^{\times})^n}$.

    Thus, replacing $\CC$ by $\vec{v} \CC$, one can assume that $\CC$ comes from the evaluation
    of a space $S \subset \F [x]_{< k+2}$. Namely, let
    \[
      \ev : \map{\F [x]}{\F^n}{f}{(f(\alpha_1), \dots, f(\alpha_n)).}
    \]
    Since $n \geq 2k+3$, we deduce that $\ev$ is injective on
    $\F[X]_{<2k+3}$.  As already said, $\CC = \ev (S)$ for some
    $k$-dimensional space $S \subset \F [x]_{<k+2}$.  Therefore,
    $\CC^2 = \ev (S^2)$ where
    $S^2 \subset (\F [x]_{<k+2})^2 = \F [x]_{<2k+3}$. Consequently,
    $\ev$ induces isomorphisms from $S$ to $\CC$ and from $S^2$ to
    $\CC^2$. Now by \cite[Theorem~8.1]{BCZ18}, the space $S$ should have the following
    shape.
    \begin{align}
\label{eq:BCZ_genus0_1}    \text{Either}\quad
      S & = \langle 1, x, x^2, \dots, x^{k-2}, x^k(x+\lambda) \rangle \quad
      \text{for some} \quad \lambda \in \F; \\
\label{eq:BCZ_genus0_2}  \text{or}\quad S & = \langle 1, x(x+\lambda) , x^2(x+\lambda), \dots, x^{k-1}(x+\lambda) \rangle \quad \text{for some} \quad \lambda \in \F.
    \end{align}
    This shows in particular a sharper inclusion:
    \[
      \CC \subset \RS_{k+1}(\vec{\alpha})
    \]
    and in addition, there exists $\vec{v} \subseteq \F^n$ with $w(\vec{v}) \geq n-1$ such that
    \[
      \vec{v}\RS_{k-1}(\alpha) \subset \CC.
    \]
    This yields the Genus 0 case.

    Now, suppose that
    $$\vec{f}\RS_{s+3}(\vec\alpha)\cap \RS_{t+3}(\vec\alpha) =\{0\}.$$
    By Theorem \ref{thm:irreducible}, all points $( \alpha_i f_i) $ lie on an irreducible curve $X$ with the following maximal degrees
    $$
    F(x,y)\coloneqq
    y^2A_{\mu+2}(x)+yB_2(x)+C_{2-\mu}(x)=0.
    $$
    By Lemma \ref{lem:genus}, the genus of $X$ is either 0 or 1. Consider$$
    S=
    \langle
    1,x,\ldots,x^{t-1},
    y,yx,\ldots,yx^{s-1}
    \rangle
    \subseteq\F(X).
    $$
    By construction,
    $ \CC=\ev(S). $ The space $S^2$ is spanned by $3k-3$ monomials:
    $$S^2= y^2 \langle 1, \ldots,x^{2s-2} \rangle+ y\langle1,\ldots,x^{s+t-2}\rangle+\langle1,\ldots, x^{2t-2}\rangle.$$
     By the degree bounds on $F$, the polynomials
    $$F,xF,\ldots,x^{k-4}F$$
    give $k-3$ linearly independent relations among them. Hence
    $$ \dim S^2\leq (3k-3)-(k-3)=2k.$$
    Since $ \ev(S^2)=\CC^2 $, $\dim S^2\ge 2k$. Hence, we have the
    equality $\dim S^2= 2k$. Applying \cite[Theorem~8.1]{BCZ18} once
    again, we deduce that, either $X$ has genus $0$, in which case we are back to
    the Genus 0 case or $X$ has genus $1$ and we get the Genus 1 case.
\end{proof}

\begin{remark}
  In the previous proof, it could appear as surprising that the non intersecting case
  may lead to a genus zero case. This actually holds be cause of the non uniqueness of the
  fundamental decomposition introduced in Proposition~\ref{prop:decomp} as already mentioned
  in Remark~\ref{rem:non_uniqueness_of_decomp}. Thus, it may happen that the code
  could have two distinct decompositions, one being intersecting and the other one
  being non intersecting. When reasoning on the non intersecting one, we obtain a curve
  description with a curve whose geometric genus is zero.
\end{remark}

\section{The arithmetic Case : descending to a non algebraically
  closed field}\label{sec:arithmetic}
Back to the usual coding theoretic setting, one could expect the ground field $\F$ to be a finite field or more generally any perfect field. However, many previous
proofs involved arguments that may fail for finite fields. The 
aim of this section is to show that the obtained structural properties on codes, namely Theorem~A ``descend'' to finite fields.
More precisely, we started from an MDS code $\CC \subset \F_q^n$ of dimension $k \geq 6$ with $n \geq 2k+3$ and such that $\CC^2$ is MDS ans $\dim \CC^2 = 2k$.
All the previous reasoning applied to the extended code $\overline{\CC} \coloneqq \CC \otimes_{\F} \Fbar$ and we will show now how to prove that even $\CC$
is either a codimension one subcode of a Reed--Solomon code or an algebraic geometry code from an elliptic curve.

Note first that part of the proofs we made concerned punctured codes
of length either $2k+2$ or $2k+3$ which were proved to have one
of the aforementioned structure. Then, the structural result was
extended to the original code via an unpuncturing operation. Interestingly, unpuncturing only involves a generator matrix of the punctured code and the quadratic forms vanishing on it. Hence since $\CC$ is defined over the ground field $\F$, it has a generator matrix with entries in $\F$ and the space of quadratic forms vanishing at the columns of this matrix should be defined over $\F$,
\emph{i.e.} have a basis of forms with coefficients in $\F$. Therefore, one can reason on the punctured codes and prove that the underlying structure (sum of RS codes or elliptic code) is defined over $\F$.

To obtain such a descent result recall the setting. We deal with codes $\DC$ which are in $\Fqbar^n$. Such code will be said to be 
\emph{defined over $\F$} if it has a basis in $\F^n$. By Speiser Lemma \cite[Chap.~V, \S~10.4, Prop.~6a]{bourbaki_algebre_4_7_1981}, this is equivalent to $\sigma (\DC) = \DC$ for any $\sigma \in \Gal (\Fbar/\F)$.

To prove that we treat separately these two cases with rather distinct approaches.

\subsection{The genus $0$ case}
In the genus 0 case, we already know from the previous sections that, up to Schur equivalence, \(\vec{v}\RS_{k-1}(\vec\alpha) \subset \overline{\CC} \subset \RS_{k+1}(\vec\alpha)\) for some $\vec\alpha \in \Fbar^n$ of weight $\geq n-1$.
Removing the ``up to Schur equivalence'' leads to: there exist $\vec v, \vec z \in \Fbar^n$
such that $w(\vec v) \geq n-1$ and $w(\vec z) = n$ and
\begin{equation}\label{eq:bounding_C}
  \vec{v} \RS_{k-1}(\vec\alpha) \subset \overline{\CC} \subset \vec{z}\RS_{k+1}(\vec\alpha).
\end{equation}
We aim to prove that both the inner and the outer code are defined
over $\F$.  The descent will rest on the two following lemmas.

\begin{lemma}\label{lem:unique_subRS}
  The code $\overline{\CC}$ has a unique Reed--Solomon subcode of codimension $1$. 
\end{lemma}

\begin{proof}
  We will follow the rectification principle used in Section~\ref{sec:rectification}.
  Replacing $\CC$ by $\vec{z}^{-1} \CC$ where $\vec z$ is defined in
  \eqref{eq:bounding_C}, we assume that $\CC$ is contained in a
  Reed--Solomon code and hence there exists
  $S \subset \Fbar[x]_{<k+1}$ of dimension $k$ such that $\CC$ is the
  image of $S$ by an evaluation map $\ev : \Fbar[x] \rightarrow \F^n$.
  Since $n \geq 2k+3$, we deduce that $\ev$ is injective on $\Fbar[x]_{2k-3}$
  and that $\ev$ induces an isomorphism between $S$ and $\CC$ and between $S^2$
  and $\CC^2$. Hence, from \cite[Theorem~8.1]{BCZ18}, we know that $S$ has shape given
  by (\ref{eq:BCZ_genus0_1}) or (\ref{eq:BCZ_genus0_2}).

  Consider first the Case (\ref{eq:BCZ_genus0_1}) and let us prove that such an $S$ contains only
  one subspace of dimension $k$ with a basis in geometric progression.
  Let $U \subset S$ of dimension $k-1$ with a basis in geometric progression. 
  The set $\deg (S)$
  equals $\{0,1, \dots, k-2, k\}$. Hence since $\deg (U)$ should be an arithmetic progression,
  the only possibility is $\deg(U) = \{0, \dots, k-2\}$. Hence $U$ should be $\langle 1, x, \dots,
  x^{k-2} \rangle$.

  Now in case (\ref{eq:BCZ_genus0_1}), then $\deg(U)$ should be
  $\{2, \dots, k\}$. Denote by $u_0, u_0 t, \dots, u_0t^{k-2}$ a basis
  of $U \subset S \subset \Fbar[x]_{<k+1}$, where $u_0 \in \Fbar[x]$
  and $t = t_1/t_2 \in \Fbar (x)$. One shows that $\deg (u_0) = 2$ and
  $\deg (t) = \deg(t_1) - \deg (t_2) = 1$. Since $U \subset \Fbar[x]$
  and $k \geq 6$, it contains $u_0 t^3$ which cannot be a polynomial
  unless $t_2$ is constant. Hence $t$ is a polynomial of degree $1$.
  Thus, after a possible change of variables, one can take $t=x$.
  Now, since $u_0 \in S$ and $\deg (u_0) = 2$, then after possibly
  replacing it by a scalar multiple $u_0 = x(x+\lambda) + \mu$ for
  some $\mu \in \Fbar$ and where $\lambda$ is the constant introduced
  in (\ref{eq:BCZ_genus0_2}). Now, since $u_0x \in U \subset S$, we
  deduce that $\mu = 0$ and hence
  $U = \langle x(x+ \lambda), x^2(x+\lambda), \dots, x^{k-1}(x+
  \lambda) \rangle$.

  This concludes the proof.
\end{proof}

\begin{lemma}\label{lem:unique_superRS}
  The code $\vec{z} \RS_{k+1}(\vec\alpha)$ is the unique Reed--Solomon containing $\overline{\CC}$.
\end{lemma}

\begin{proof}
  Using the same approach as in the previous proof, let us prove that given a space of polynomials
  $S$ of shape either~(\ref{eq:BCZ_genus0_1}) or (\ref{eq:BCZ_genus0_2}), then $S$ is contained
  in a unique space with a basis in geometric progression.

  Let $V \supset S$ such that
  $V = \langle v, v t, \dots, v t^k \rangle$ where
  $v, t = t_1/t_2 \in \Fbar(x)$. In both cases, the degree sequence
  $\deg(V)$ should be $\{0, \dots, k\}$.  This yields
  $\deg(t) = deg(t_1)-deg(t_2) = \pm 1$. Possibly replacing $v$ by
  $vt^{k}$ and $t$ by $t^{-1}$, one can assume that $deg t = 1$ and
  $\langle v \rangle = S\cap Fbar$. Hence $v$ is a constant and, up
  to a change of variable one can take $t = x$. This proves the result.
\end{proof}

Back to (\ref{eq:bounding_C}). We know that $\overline{\CC}$ has a
basis over $\F$ and hence, by Speiser lemma \cite[Chap.~V, \S~10.4,
Prop.~6a]{bourbaki_algebre_4_7_1981},
$\sigma (\overline{\CC}) = \overline{\CC}$ for any
$\sigma \in \Gal (\Fbar/\F)$. Now if $w(\vec v) = n-1$ then
$\vec{v} \RS_{k-1}(\vec\alpha)$ is nothing but the shortening of
$\overline \CC$ at one position, which should be defined over $\F$.
Otherwise, $\vec{v}\RS_{k-1}(\vec\alpha)$ is a Reed--Solomon code contained
in $\overline{\CC}$ and so is $\sigma (\vec{v}\RS_{k-1}(\vec\alpha))$
for any $\sigma \in \Gal (\Fbar / \F)$. Now, from Lemma~\ref{lem:unique_subRS}
we deduce that
\[\forall \sigma \in \Gal (\Fbar/\F), \qquad\sigma (\vec{v}\RS_{k-1}(\vec\alpha)) 
 = \vec{v}\RS_{k-1}(\vec\alpha).\]
Hence, the inner code $\vec{v}\RS_{k-1}(\vec\alpha)$ is defined over $\F$.
Similarly the use of Lemma~\ref{lem:unique_superRS} shows that the outer code
$\vec{z}\RS_{k+1}(\vec{\alpha})$ is defined over $\F$ either.

\medskip

\noindent \textbf{Conclusion.} The inclusions~(\ref{eq:bounding_C}) descend over $\F$,
in particular, both the inner and the outer codes are defined over $\F$. In particular
they are MDS codes (as Reed-Solomon codes) whose product has dimension $2k-1$, which, from
\cite[Theorem~23]{MZ15} shows that the codes are Reed-Solomon codes over $\F$ with the same
evaluation sequence. The concludes the proof of Theorem~A in the genus $0$ case.

\subsection{The genus $1$ case}
In the genus 1 case, the situation is more complicated since here we know that $\overline{\CC}$
is a code from an elliptic curve but we cannot directly claim that the elliptic curve, the divisor and the evaluation points are defined over $\F$. Here we adopt another approach that is strongly inspired from \cite{MCMMP14}.

Denote by $\mathcal{E}, G, P_1, \dots, P_n$ the elliptic curve, the divisor and the sequence of points such that $\overline{\CC} = C_L(D, G)$ where $D = P_1 + \cdots + P_n$. Here, all this data is define over $\Fqbar$ and we aim to prove that they actually come from data over $\F$.
Let $M \in \F^{k\times n}$ be a generator matrix for $\CC$ and let $f_1, \dots, f_{k}$
be a basis of $L(G)$ such that $(f_i(P_1), \dots , f_i(P_n))$ when $i$ ranges over $[n]$
are the rows of $M$.
Also, consider the map:
\[
\varphi : \map{\mathcal{E}}
{\mathbb{P}^{k-1}}
{P}
{(f_1(P) : \cdots : f_k(P)).}
\]
This map is well-known to be an embedding as soon as $\deg G \geq 2g+1$ where $g$ is the curve's genus. Here $g=1$ and $\deg G = k \geq 6$. Hence $\varphi$ is a smooth embedding of $\mathcal{E}$
and the image of the $P_i$'s are nothing but the points whose homogeneous coordinates are the columns of $M$.

Next, from Saint Donat \cite{SaintDonat1972}, the image $\varphi(\mathcal E)$ is an intersection of quadrics.
In particular, the corresponding homogeneous ideal $\mathcal{I}(\varphi(\mathcal{E})) \subset \Fqbar [x_1, \dots, x_k]$ is generated by forms of degree $2$.
Next, denote by $\mathcal{P} \coloneqq \{P_1, \dots, P_n\}$ and consider the ideal $\mathcal{I}(\varphi(\mathcal P))$. Since $\varphi (\mathcal P) \subset \varphi (\mathcal E)$ we get
$\mathcal{I}(\varphi(\mathcal E)) \subset \mathcal{I}(\varphi(\mathcal P))$.
In particular, denoting by $\mathcal{I}_2$ the subspace of degree 2 forms in the ideals, we deduce
that
\(
\mathcal{I}_2(\varphi(\mathcal E)) \subset \mathcal{I}_2(\varphi(\mathcal P))
\)
From \cite[Prop.~14]{MCMMP14}, we show that the above inequality is an equality:
\[\mathcal{I}_2(\varphi(\mathcal E)) = \mathcal{I}_2(\varphi(\mathcal P))\]
Next, since the homogeneous coordinates of the elements of $\varphi(\mathcal P)$ are 
given by the columns of $M \in \F^{k\times n}$, we deduce that $\varphi(\mathcal P)$ is defined over $\F$ and hence $\mathcal{I}_2(\varphi(\mathcal P))$ has a basis in $\F [x_1, \dots, x_k]$.
Hence, so does $\mathcal{I}_2(\varphi(\mathcal E))$ and, as already mentioned, Saint Donat's work entail that $\mathcal{I}(\varphi(\mathcal E))$ is generated by its degree 2 elements, thus, this ideal has a system of generators in $\F [x_1, \dots, x_k]$. Consequently $\varphi(\mathcal E)$
can be defined by a system of equations with coefficients in $\F$. Since $\varphi(\mathcal E)$
is isomorphic to $\mathcal E$ we deduce that $\mathcal E$ is defined over $\F$. Similarly,
the fact that the elements $\varphi(P_i)$ are $\F$-rational points in $\mathbb{P}^{k-1}$
show that the $P_i$'s are $\F$-rational points. Finally, it is well-known that $G$ is linearly equivalent to the cut-out divisor of $\varphi(\mathcal E)$ by a hyperplane of $\mathbb{P}^{k-1}$.

In summary, the curve $\varphi(\mathcal E)$ is defined over $\F$ and the evaluation points $\varphi(P_1), \dots, \varphi(P_n)$ are $\F$-rational and  $G$ is linearly equivalent to the cut out of $\varphi(\mathcal E)$ by an arbitrary hyperplane of $\mathbb{P}^{k-1}$. Denote by $G'$ such a cut out divisor by an $\F$-rational hyperplane. Such a cut out divisor is defined over $\F$ too. 

Thus, we deduce that $\CC = \vec{v} C_L(\mathcal{P}, G')$
where $C_L(\mathcal{P}, G')$ is an algebraic geometry code over $\F$
and $\vec{v} \in \Fqbar^n$. Similarly to the genus 0 case, $\vec{v}$ should be in $\F^n$, otherwise, since $\CC$ is defined over $\F$, we should also get $\overline{\CC} = \sigma(\vec{v}) (C_L(\mathcal{P}, G') \otimes_{\F} \Fbar)$ for any $\sigma \in \Gal(\Fbar/\F)$. Consequently $\langle 1, \vec{v}^{-1}\sigma (\vec{v})\rangle \overline{\CC} = \overline{\CC}$ and hence $C_L(\mathcal{P}, G')$ would have a non trivial stabiliser algebra. However, since $\overline \CC$ is MDS, from \cite[Lemma~13]{MZ15} it should have a trivial stabilizer algebra, which permits to conclude that $\vec{v} \in \F^n$ either.

This concludes the proof of Theorem~A in the genus 1 case.

\section*{AI policy}
No AI was used for the realisation of this work.  All the contents of
this article, the text, the statements and their proofs are the
results of pure human thinking and writing.

\section*{Note}
When finishing the paper we observed that the reference \cite{LY26} by Li and Yuan appeared
on ArXiv two weeks before. It seems that the present article has results in common with
this reference while the techniques differ.

\bibliographystyle{alpha}

\begin{thebibliography}{MCMMP14}

\bibitem[BCZ18]{BCZ18}
Christine Bachoc, Alain Couvreur, and Gilles Zémor.
\newblock Towards a function field version of {Freiman's} theorem.
\newblock {\em Algebraic Combinatorics}, 1(4):501--521, 2018.

\bibitem[BL17]{bl15}
Vincent Beck and C{\'e}dric Lecouvey.
\newblock Additive combinatorics methods in associative algebras.
\newblock {\em Confluentes Math.}, 9(1):3--27, 2017.

\bibitem[BLR98]{BLR98}
Y.~F. Bilu, V.~F. Lev, and I.~Z. Rusza.
\newblock Rectification principles in additive number theory.
\newblock {\em Discrete Comput. Geom.}, 19, 1998.

\bibitem[Bou81]{bourbaki_algebre_4_7_1981}
Nicolas Bourbaki.
\newblock {\em {\'E}l{\'e}ments de math{\'e}matique. {A}lg{\`e}bre. {C}hapitres
  4 {\`a} 7}.
\newblock {\'E}l{\'e}ments de math{\'e}matique. Masson, Paris, 1981.
\newblock R{\'e}{\'e}dition chez Springer en 2006 (ISBN 978-3-540-33850-5).

\bibitem[BSZ17]{bsz17}
Christine Bachoc, Oriol Serra, and Gilles Z{\'e}mor.
\newblock An analogue of {V}osper's theorem for extension fields.
\newblock {\em Math. Proc. Cambridge Philos. Soc.}, 163(3):423--452, 2017.

\bibitem[BSZ18]{bsz18}
Christine Bachoc, Oriol Serra, and Gilles Z{\'e}mor.
\newblock Revisiting {K}neser's theorem for field extensions.
\newblock {\em Combinatorica}, 39(4):759--777, 2018.

\bibitem[CMCP17]{CMP17}
Alain Couvreur, Irene M{\'a}rquez-Corbella, and Ruud Pellikaan.
\newblock Cryptanalysis of {M}c{E}liece cryptosystem based on algebraic
  geometry codes and their subcodes.
\newblock {\em IEEE Trans. Inform. Theory}, 63(8):5404--5418, 2017.

\bibitem[CR21]{CR21}
Alain Couvreur and Hugues Randriambololona.
\newblock {\em Algebraic geometry codes and some applications}, pages 307--362.
\newblock Chapman and Hall/CRC, 2021.

\bibitem[CZ24]{CZ24}
Alain Couvreur and Gilles Z{\'e}mor.
\newblock Freiman $3k-4$ theorem for function fields.
\newblock ArXiv:2408.00183, 2024.

\bibitem[HLX02]{hlx02}
Xiang-Dong Hou, Ka~Hin Leung, and Qing Xiang.
\newblock A generalization of an addition theorem of {K}neser.
\newblock {\em J. Number Theory}, 97:1--9, 2002.

\bibitem[HP03]{HP03}
W.~Cary Huffman and Vera Pless.
\newblock {\em Fundamentals of Error-Correcting Codes}.
\newblock Cambridge University Press, 2003.

\bibitem[HR00]{HR00}
Yahya~Ould Hamidoune and Oystein~J. Rodseth.
\newblock An inverse theorem mod $p$.
\newblock {\em Acta Arithmetica}, 92(3):251--262, 2000.

\bibitem[HSZ08]{HSZ08}
Yahya~Ould Hamidoune, Oriol Serra, and Gilles Zémor.
\newblock On the critical pair theory in abelian groups: Beyond {Chowla's}
  theorem.
\newblock {\em Combinatorica}, 28(4):441--467, 2008.

\bibitem[L{\etalchar{+}}25]{Liu+25}
Wei Liu et~al.
\newblock Column twisted {Reed-Solomon} codes as {MDS} codes.
\newblock ArXiv:2507.08755, 2025.

\bibitem[LY26]{LY26}
Yangcheng Li and Pingzhi Yuan.
\newblock Quadratic hulls of mds arcs and the ball--pepe projection conjecture,
  2026.

\bibitem[MCMMP14]{MCMMP14}
Irene M{\'a}rquez-Corbella, Edgar Mart{\'i}nez-Moro, and Ruud Pellikaan.
\newblock On the unique representation of very strong algebraic geometry codes.
\newblock {\em Des. Codes Cryptogr.}, 70(1-2):215--230, 2014.

\bibitem[Mum70]{Mum70}
David Mumford.
\newblock Varieties defined by quadratic equations.
\newblock In {\em Questions on Algebraic Varieties ({C.I.M.E.}, {III} Ciclo,
  Varenna, 1969)}, pages 29--100. Edizioni Cremonese, 1970.

\bibitem[MZ15]{MZ15}
Diego Mirandola and Gilles Zémor.
\newblock Critical pairs for the product {Singleton} bound.
\newblock {\em IEEE Trans. Inform. Theory}, 61(9):4928--4937, 2015.

\bibitem[Ran15]{Ran15}
Hugues Randriambololona.
\newblock On products and powers of linear codes under componentwise
  multiplication.
\newblock In {\em Algorithmic Arithmetic, Geometry and Coding Theory}, volume
  637 of {\em Contemp. Math.} Amer. Math. Soc., 2015.

\bibitem[SD72]{SaintDonat1972}
Bernard Saint-Donat.
\newblock Sur les {\'e}quations d{\'e}finissant une courbe alg{\'e}brique.
\newblock {\em Comptes Rendus Hebdomadaires des S{\'e}ances de l'Acad{\'e}mie
  des Sciences, S{\'e}rie A}, 274:324--327, 487--489, 1972.

\bibitem[Sti09]{Sti09}
Henning Stichtenoth.
\newblock {\em Algebraic function fields and codes}, volume 254 of {\em
  Graduate Texts in Mathematics}.
\newblock Springer-Verlag, second edition, 2009.

\bibitem[TVN07]{TVN07}
Michael Tsfasman, Serge Vlăduţ, and Dmitrii Nogin.
\newblock {\em Algebraic geometric codes. Basic notions}.
\newblock American Mathematical Society, 2007.

\bibitem[Vos56]{Vos56}
A.~G. Vosper.
\newblock The critical pairs of subsets of a group of prime order.
\newblock {\em Journal of the London Mathematical Society}, s1-31(2):200--205,
  1956.

\bibitem[Wes24]{Wes24}
Mieke Wessel.
\newblock On {Freiman's} theorem in a function field setting.
\newblock {ArXiv preprint.} 2405.10724, 2024.

\end{thebibliography}
\newcommand{\etalchar}[1]{$^{#1}$}

\end{document}